\documentclass[aps,
prresearch,
twocolumn,
superscriptaddress,
10pt,
nofootinbib,
floatfix,
longbibliography]{revtex4-2}

\usepackage{amsmath,amssymb}
\usepackage{graphicx}
\usepackage[dvipsnames]{xcolor}
\usepackage[colorlinks=true,linkcolor=blue,citecolor=blue,urlcolor=blue]{hyperref}
\usepackage{orcidlink}

\begin{document}

\title{Context-dependent coherent errors of CZ gates and their correction with virtual Z rotations}

\author{Unai P\'erez Uribe\,\orcidlink{0009-0000-9944-2578}}
\email{[unaiperezuribe@gmail.com]}

\author{Aitor Moreno Fdz de Leceta\,\orcidlink{0000-0003-0556-4457}}
\email{aitormoreno@lksnext.com}
\affiliation{LKS Next Quantum Group, Goiru Kalea, 7, 20500 Arrasate-Mondragón, Gipuzkoa, Spain}

\date{\today}

\begin{abstract}
Learning and correcting the coherent errors of quantum gates usually
assumes that a gate makes the same error every time it is executed,
whether it is characterized in isolation or in a periodic sequence. We test this assumption on layers of CZ gates of an IBM Heron
processor, without access to its pulses, learning the effective rotation of every qubit and the conditional
phase of every pair from untwirled tomographic data for sequences of
up to six layers, over five calibrations and in two regions of the
processor. The coherent error of a CZ gate depends on whether another
CZ gate acts on the same pair immediately before or after it, to the
point of changing sign, and so does its conditional phase. A model
with one channel for each of four temporal contexts predicts deeper
circuits that it has not seen. The effect fades within 64~ns for the most affected qubit, but not
monotonically, and lasts longer for another, and an echo test places
it in the gate that follows another one, consistent with a memory of
the flux pulses. We correct
it with virtual $Z$ rotations that depend on the context of each gate,
with predictions fixed before the experiments. With angles learned in the same calibration, in the region with the
largest effect, the correction removes 92\% of the error above the
shot-noise floor in the one-body expectation values of circuits of
four and six layers, and 85 to 87\% in the two-body ones; what remains
is the context-dependent conditional phase, as predicted, which no
virtual rotation can cancel. In a second region, where no gate shows a
large effect, it removes 56 to 65\%. A correction calibrated on an isolated gate, in contrast, fails, and
where the effect is large makes the circuit worse; there, one
calibrated on a periodic sequence fails at depths other than the one
used to calibrate it. The unit that noise models and corrections must describe
is therefore a gate in its context, and the protocol to learn and
correct it uses only standard gates, available to any user of a cloud
processor.
\end{abstract}

\maketitle

\section{Introduction}
\label{sec:intro}

Noise models for quantum error mitigation are usually learned after
Pauli twirling, which converts the coherent errors of a layer of gates
into stochastic Pauli noise~\cite{Wallman2016,Hashim2021} and makes the
resulting channel sparse and efficiently
learnable~\cite{Temme2017,vandenBerg2023}. Many circuits, however, are
executed without twirling, and there the coherent errors remain. In a
previous work, we learned the full noise channel of layers of CZ gates
on an IBM Heron processor from untwirled
data~\cite{PerezUribe2026}. We found that single-qubit coherent errors
account for most of the structure that a model can predict, and that
they are mostly rotations about the $Z$ axis, accompanied by smaller two-body $ZZ$ terms. Rotations about $Z$ can in
principle be cancelled at no cost by virtual $Z$ gates, which are
implemented as changes of the reference frame of the
qubits~\cite{McKay2017}. That work, however, characterized each layer
once, between state preparation and measurement, and left open whether
the channel learned in this way describes the same layer within a
deeper circuit.

Learning these errors, and correcting them, relies on an assumption
that is rarely tested: that a gate applies the same error every time
it is executed. Protocols that characterize coherent errors amplify
them by repeating a layer~\cite{Kaufmann2025}. Cycle error
reconstruction folds a cycle several times to estimate its error
profile, including its coherent part~\cite{CarignanDugas2024}. Lindblad
generators are learned from the decay of observables under repeated
applications of the same layer~\cite{vandenBerg2025}, and
tensor-network channels have been fitted jointly to several
repetition counts of a layer under the assumption that every
repetition applies the same channel~\cite{Fernandez2026}. Corrections in software follow a similar logic. Floquet calibration
learns the parameters of two-qubit gates from periodic sequences of the
same gate, that is, in the periodic context in which they are then
used, and compensates their phase errors with single-qubit $Z$
rotations around every occurrence of the
gate~\cite{Neill2021,CirqFloquet}. The coherent terms of a pulse can
also be fitted to repetitions of it and absorbed into the gate
definition~\cite{Kakkar2025}, and context-aware compilation compensates
coherent crosstalk with rotations that depend on which gates and idle
periods share a layer, computed from the static couplings of the
device~\cite{Seif2024}. Noise models that go beyond Markovian errors
describe them as stochastic, temporally correlated fluctuations of the
dephasing and control parameters of each qubit, and still compose the
same gate-level map for every application of a gate~\cite{Oda2026}.
In these approaches, a gate is characterized in one context, isolated,
periodic or simultaneous with others, and its error is assumed to carry
over to the other positions in which it appears.

That assumption is known to fail in some settings. At the level of the
pulses, the control lines distort flux pulses and leave tails, so that
the action of a pulse depends on those applied before it. This is
corrected by predistortion~\cite{Rol2020,Li2025}, by pulses robust to
slow distortions~\cite{Rol2019}, or by optimizing the pulse against the
memory of the line~\cite{Song2026}, and it shows directly in the error
of two consecutive CZ gates~\cite{Glaser2024}. In processors with tunable couplers, imperfect predistortion of the
flux pulse of the coupler was identified early on as a source of
coherent errors over repeated gates~\cite{Collodo2020}. The step
response of that pulse has since been measured and corrected, which
reduced the phase errors of several layers of CZ gates~\cite{Li2025},
and distortions shorter than 10~ns, which keep the gate from closing
and make its conditional phase drift with the number of repetitions,
have been compensated with an additional control parameter of the
pulse~\cite{Zhao2026}. On processors
of frequency-tunable qubits, the slow settling of the qubit frequencies
after flux pulses made the errors of random circuits larger than
predicted from their parts, which short idle times after the two-qubit
gates removed~\cite{Morvan2024}. The same effect made the fidelity of a
periodic sequence of two layers of controlled-phase gates depart from
that predicted from each layer despite Floquet calibration, and was
compensated by calibrating the conditional and single-qubit phases of
each layer in the context of the other~\cite{Bao2025}. At the level of
the gates, the error of a cycle has been found to depend on the
scheduling of its instructions, and its coherent part has been
corrected at compilation for each twirled cycle on IBM
devices~\cite{CarignanDugas2023}; benchmarks that repeat a gate or
subcircuit within its surrounding circuit are designed to capture such
context effects~\cite{Debroy2023}. On a five-qubit cloud processor,
gate set tomography has shown that the error of an idle operation
depends on the single-qubit gate that precedes it~\cite{Moueddene2021},
and context-dependent errors can be detected in
general~\cite{Rudinger2019}. These works establish that the context of
a gate matters, but leave open how the error of a CZ gate depends on
its temporal context as seen by the user of a cloud processor after
its calibration by the provider, without access to the pulses: which
part of the error depends on the neighboring gates, how large it is,
how fast it decays and in which gate it is acquired, and how it changes
across calibrations. They also leave open whether a user can correct
it at compilation, not for a cycle in a fixed context, but for the same
gate in its different contexts. If the effect is large, a correction
calibrated on an isolated gate and one calibrated on a periodic
sequence would both be wrong for a circuit that is neither, which is
the case of most circuits. Processors with fixed-frequency qubits and
tunable couplers, such as the IBM Heron processors, are a clean setting
to study it: their qubits receive no flux pulses, so a memory of flux
pulses can only act through the couplers.

Here we show that, for the CZ gates of an IBM Heron processor, the
assumption fails, and that the single-qubit part of the resulting error
can be corrected at compilation by the user, at no cost in time or
fidelity. Repeating a layer of six CZ gates up to six times, we
find that the coherent error of a CZ gate depends on whether another CZ
gate acts on the same pair immediately before or after it, to the point
that the rotation about $Z$ of one qubit changes sign, and that the
conditional phase of the gate depends on its context as well. A model
with one channel for each temporal context predicts deeper circuits
that it has not seen. The effect persists over five calibrations and
appears in a second region of the processor; it fades within 64~ns for the most affected qubit, but not
monotonically, and lasts longer for another, and it is acquired during
the gate that follows another one.
Virtual $Z$ rotations that depend on the context of each gate, with
angles learned in the same calibration and predictions registered
before the experiment, remove 92\% of the error above the shot-noise floor in circuits of
four and six layers in the region with the largest effect, and the context-dependent
conditional phase, which they cannot reach, sets what remains. 
A correction calibrated on an isolated gate, which ignores the context,
fails in both regions: it makes the circuits of the region with the
largest effect worse than no correction at all, and leaves those of the
other region unchanged. A correction calibrated on a periodic sequence
fails away from the depth used to calibrate it where the effect is
large. All of these measurements use only standard gates and require no
access to the pulses, so the same protocol can be applied by any user
of a cloud processor to learn and correct the context dependence of its
gates.

The paper is organized as follows. Section~\ref{sec:methods} describes
the device, the datasets and how the effective rotations and the
context model are learned from them, together with the protocol of the
correction. Section~\ref{sec:context} presents the context dependence
of the single-qubit rotations and of the conditional phase, its
stability across calibrations and its generality.
Section~\ref{sec:dynamics} studies its dynamics: its time scale, the
gate during which it is acquired, and its consequences for deeper
circuits. Section~\ref{sec:correction} tests the correction in
hardware. Section~\ref{sec:discussion} discusses the implications for
noise learning and error mitigation, and Sec.~\ref{sec:conclusions}
concludes.

\section{Setup and methods}
\label{sec:methods}

\subsection{Device, layers and tomographic settings}
\label{subsec:device}

All experiments were carried out on the backend
\texttt{ibm\_basquecountry}, a 156-qubit Heron~r2 processor whose
qubits are connected following the heavy-hex
topology~\cite{Chamberland2020}, and whose native gates are the CZ gate
and the single-qubit gates $\sqrt{X}$, $X$ and $R_Z$. The rotations
$R_Z$ are virtual: they are implemented as changes of the reference
frame of the qubit, last no time and add no error~\cite{McKay2017}. We
use the same 16-qubit subgraph as in Ref.~\cite{PerezUribe2026}, formed
by two rows of seven qubits, Q86 to Q92 and Q106 to Q112, connected through Q97 and Q98, which we call zone~1.

Our main object is Layer~B$_\text{odd}$ of Ref.~\cite{PerezUribe2026},
which applies six CZ gates in parallel, on the pairs Q87--Q88,
Q89--Q90, Q91--Q92, Q106--Q107, Q108--Q109 and Q110--Q111, and leaves
Q86, Q97, Q98 and Q112 idle. All six gates last 68~ns, so the layer
lasts 68~ns. Of the three layers characterized in that work, this is
the one with the largest coherent errors, and since every qubit takes
part in at most one gate, repeating it preserves its partition into
pairs. To test whether our findings are specific to this layer, we
also repeat Layer~B$_\text{even}$, which acts on the pairs Q86--Q87,
Q88--Q89, Q90--Q91, Q107--Q108, Q109--Q110 and Q111--Q112. In this
layer the gate between Q109 and Q110 lasts 84~ns, and the other five
68~ns.

To test whether they are specific to these qubits, we also apply
Layer~B$_\text{odd}$ on a second region of the processor, zone~2,
formed by Q16, Q21 to Q26, Q36, Q37, Q40 to Q45 and Q56. Among the
16-qubit subgraphs with the same connectivity as zone~1, we chose it
for its reported CZ and readout errors and coherence times. The pairs
Q25--Q37, Q45--Q44, Q43--Q56, Q16--Q23, Q22--Q21 and Q36--Q41 take the
place of Q87--Q88, Q89--Q90, Q91--Q92, Q106--Q107, Q108--Q109 and
Q110--Q111, and Q26, Q24, Q42 and Q40 that of the idle qubits Q86, Q97,
Q98 and Q112. The two regions have the same graph, but not the same
physical arrangement: all the pairs of zone~1 lie within a row, whereas
two of the pairs of zone~2, Q25--Q37 and Q36--Q41, include a qubit of
the links between rows. All six gates of the layer also last 68~ns in zone~2.

The circuits are those of Ref.~\cite{PerezUribe2026}, with the layer
applied $k$ times in a row. Each circuit prepares a product input state,
with every qubit in one of the four states of a symmetric
informationally complete set, applies the layer $k$ times, rotates every
qubit to the $X$, $Y$ or $Z$ basis and measures all sixteen qubits.
Consecutive layers are separated by barriers, which prevent the
transpiler from cancelling pairs of CZ gates. Circuits were transpiled
with Qiskit~\cite{JavadiAbhari2024} at optimization level~1 with a
fixed layout, and executed with the Sampler primitive without
dynamical decoupling or Pauli twirling~\cite{IBMSamplerOptions}, so
that the data contain the coherent errors of the gates as executed.
Scheduled with the durations of the device, the CZ gates of a pair in
consecutive layers of Layer~B$_\text{odd}$ follow each other without
any idle period in most circuits. The exceptions, in which a gap of 32
or 64~ns appears at the first or last junction of a sequence, affect a
few percent of the junctions and are quantified in
Appendix~\ref{app:gaps}, together with the barriers used for
Layer~B$_\text{even}$, whose longer gate between Q109 and Q110 would
otherwise delay the other five pairs.

Each layer of a sequence therefore acts in one of four temporal
contexts. A layer applied once, with $k=1$, is \emph{isolated}: its CZ
gates are preceded by the preparation and followed by the basis
rotation, both made of single-qubit gates. In a sequence with $k\geq2$,
the \emph{first} layer is followed immediately by another CZ gate on
the same pair, the \emph{last} one is preceded by one, and every
\emph{intermediate} layer has CZ gates on both sides. A model of the
noise learned from isolated layers, as in
Ref.~\cite{PerezUribe2026} and in most noise-learning protocols,
implicitly assumes that the error of a layer does not depend on its
context.

\subsection{Datasets}
\label{subsec:datasets}

We use five datasets, executed on 18, 20 and 21 October 2026 and on
25 and 30 November 2026, each in a different calibration of the device
(control, depth, separation, verification and correction datasets,
respectively). The first four were each executed as a single job, and
the last one as two jobs in the same calibration; the device was not
recalibrated during any of them.

Within a job, the circuits of all blocks were shuffled
with a fixed seed, so that any drift during the job affects every
block equally, and calibration circuits for the readout were
interleaved at the beginning, at one and two thirds, and at the end of
the job. Every circuit was executed with 1000 shots, except for some blocks of
the verification and correction datasets, described below. In the depth, separation, verification and correction datasets, the
blocks with $k\neq1$ use the same 100 settings, the test settings of the
main dataset of Ref.~\cite{PerezUribe2026}, so that the data at
different depths can be compared setting by setting; in the correction
dataset, every block uses them, and the circuits act on the 32 qubits
of both zones at once, with the same settings in each.

The \emph{depth dataset} contains Layer~B$_\text{odd}$ applied once on
the 1000 settings of Ref.~\cite{PerezUribe2026}, of which the 800
training settings are used to learn the isolated layer, and the 100
test settings applied $k=0$, 2, 3 and 4 times, where $k=0$ is the same
circuit without any CZ gate. The \emph{separation dataset} contains
the layer applied once on 400 settings, the 300 training and 100 test
settings of the main dataset, and the 100 test settings applied $k=0$
to 4 times. It adds sequences in which consecutive layers are
separated by an idle period or by two $X$ gates of the same total
duration, 64~ns, with $k=2$ to 4, and by an idle period of 512~ns with
$k=2$ and 4, together with a block without CZ gates in which the qubits
wait for 512~ns.

The \emph{control dataset} was executed in the same job as the control
dataset of Ref.~\cite{PerezUribe2026}, which also contained, in blocks
not analyzed there, the layer applied two and four times on 100
settings drawn independently of the main dataset.

We use it only to test the reproducibility of the context effect through the
rotation of an intermediate layer, which requires no block with $k=0$
or 1.

The \emph{verification dataset} was designed after the analysis of the
other three, and the predictions of the context model for each of its
blocks were computed before it was executed. It contains three
groups of blocks. The first tests the correction: the circuits of the
depth dataset with $k=1$ to 4 and a new sequence with $k=6$, executed
without correction, and those with $k=4$ and 6 executed again with the
virtual $Z$ rotations of the context model after every CZ gate. The
block with $k=4$ is also executed with the rotation of an isolated
layer after every CZ gate, the correction that a calibration on
isolated gates would give. The circuits with $k\leq4$ are the
transpiled circuits of the depth dataset, to which only the virtual
rotations are added, so that their timing is identical to that with
which the angles were learned (Appendix~\ref{app:circuits}). The
second group measures the time scale of the effect, with sequences of
four layers in which consecutive layers are separated by an idle period
$\tau$ of 0, 8, 16, 32 and 64~ns, together with blocks with $k=0$ and 1
and a block without CZ gates in which the qubits wait for 192~ns, all
with barriers around every layer, so that the gap between consecutive
CZ gates is exactly $\tau$ in every pair and circuit. The third group
applies Layer~B$_\text{even}$ once and four times, with barriers on
each pair, so that the CZ gates of every pair follow each other
without any gap. The blocks of the first group, and the block with
$k=1$ of the second, were executed with 1000 shots per circuit, and
the others with 500. The dataset was executed on 25 November 2026 as a
single job of 1940 circuits and $1.518\times10^{6}$ shots, during which
none of the reported parameters of our sixteen qubits and twelve pairs
changed.

The \emph{correction dataset} was designed after the analysis of the
verification dataset, to measure the correction with angles learned in
the same calibration, to localize the context effect in time and to
test its generality. Every block applies Layer~B$_\text{odd}$ in zones~1
and~2 simultaneously. A first job contains the blocks with $k=0$ to 3,
from which we learn the context model of each zone. A second job,
submitted three minutes after the first had finished once the corrections had been computed,
contains the blocks with $k=4$ and 6 executed without correction and
with the virtual $Z$ rotations of the context model learned in the
first job, and the blocks of the echo test of
Sec.~\ref{subsec:res_echo}, in which an $X$ gate on every qubit with a
CZ gate is inserted between two consecutive layers, with their
controls. A block in which only zone~1 executes the layer tests for
crosstalk between the zones. The predictions for every block of the
second job were fixed before it was submitted
(Appendix~\ref{app:prereg}). The reported properties of the device
did not change between the two jobs. The blocks of the echo test and of the crosstalk control were executed
with 500 shots per circuit, and the others with 1000.

\subsection{Effective angles and the context model}
\label{subsec:learning}

We do not use the tensor-network model of Ref.~\cite{PerezUribe2026}
here. For Layer~B$_\text{odd}$, that work found the correlations of
the learned channel confined to the pairs of each CZ gate, and models
built from single-qubit unitaries and Pauli noise recovered 71 to 80\%
of the improvement of the full model over the ideal circuit, with the
coherent part dominated by single-qubit rotations about $Z$ and, among
the two-body terms, by the conditional phases of the gates. We
therefore describe each block by single-qubit unitaries, one-body
Pauli noise and the conditional phase of every pair, which are cheap
to fit and to compose, and whose parameters can be compared directly
across depths and calibrations.

For every block with $k$ layers, we fit a channel that acts after the
ideal circuit, that is, after the preparation and the $k$ ideal layers
and before the basis rotation. It consists of a phase
$\exp(-\mathrm{i}\gamma_{ij} Z_iZ_j/2)$ on every pair $ij$ with a CZ
gate, followed by an arbitrary unitary
$U_i=\exp[-\mathrm{i}(\theta^x_i X+\theta^y_i Y+\theta^z_i Z)/2]$ on
every qubit and a one-body Pauli channel, with the readout
matrices measured in the same job and the likelihood of
Ref.~\cite{PerezUribe2026}. A deviation $\gamma$ of the conditional
phase from its ideal value corresponds to a conditional phase error of
$2\gamma$, in the convention of Ref.~\cite{PerezUribe2026}.

We call $\theta^z_i$ the effective angle of qubit $i$ in that block.
It is absolute: it includes a small rotation due to state preparation
and measurement, which the block with $k=0$ measures and which is the
same for every $k$, so that the rotation accumulated by the layers is
$\theta^z_i(k)-\theta^z_i(0)$. Their uncertainties, and those of every quantity derived from them,
come from a nonparametric bootstrap over the settings with 2000
replicas, with the same resampling weights for all blocks and models
of a dataset, so that differences between blocks that share their
settings are paired (Appendix~\ref{app:fit}). These uncertainties are
typically 30\% larger than those given by the Fisher information of the
fit, which indicates a variation between settings that the model does
not capture. Adding to the model an excited population of each qubit at
initialization, which in Ref.~\cite{PerezUribe2026} accounted for part
of the calibrated readout error, improves the likelihood slightly,
only in the blocks with odd $k$, and changes no effective angle by more
than a fifth of its uncertainty (Appendix~\ref{app:fit}).

The conditional phases are needed for the pairs in which they are
large. Without them, the model attributes part of the conditional phase
of a pair to the single-qubit rotations of its two qubits, differently
in each setting, which biases the angles and inflates their
uncertainties. With them, the effective angles agree with the $Z$ phases
of the general two-qubit channels of Appendix~\ref{app:pairs} within one standard deviation in 96\% of 156
comparisons, with a median difference of 2.4~mrad and none beyond
1.7 standard deviations; without them, in 76\%, with differences of up
to 4.2 standard deviations and 46~mrad. For Q87, the qubit with the
largest context effect, the conditional phase reduces the uncertainty of
its context-dependent rotation by almost half without changing its
value beyond one standard deviation.

To predict deeper circuits, we compose models of single layers with the
ideal CZ gates between them. Since every gate of the layer acts within
a pair of qubits that takes part in no other gate, the composition is
exact within each pair and the outcome distribution of the sixteen
qubits is a product over the six pairs and four idle qubits. The \emph{context model} assigns one channel to each of the four
temporal contexts of Sec.~\ref{subsec:device}, of the same form as
above: a single-qubit unitary followed by one-body Pauli noise on every
qubit, preceded by the conditional phase of every pair, acting after the
ideal layer.

It predicts a sequence of $k$
layers by chaining them, with the ideal CZ gates in between: the
isolated channel for $k=1$, and for $k\geq2$ the first channel, $k-2$
intermediate ones and the last one. The channels are fitted in
sequence, with the others fixed: the isolated one to the data with
$k=1$, the first and last together to those with $k=2$, and the
intermediate one to those with $k=3$. Since rotations about $Z$

and conditional phases commute with the CZ gates and the first and last
layers always appear together, only the sum of their rotations about
$Z$, and of their conditional phases, is determined, and we split each
equally between them; their other components are fitted freely.

The errors of state preparation and measurement occur once per
circuit and are absorbed by the isolated, first and last channels,
which are adjacent to them, so the intermediate channel describes the
error of a gate inside a sequence alone
(Appendix~\ref{app:identifiability}). The model then predicts any
$k\geq4$ with no further parameter, and we use the blocks with $k=4$
and 6 to test it out of sample.

We compare it with two models that ignore the context. The
\emph{composed single-layer model} applies the channel learned with
$k=1$ to every layer. Since this channel contains the errors of state
preparation and measurement, which occur only once per circuit, we
remove them as in Ref.~\cite{PerezUribe2026}: with
$\mathcal{S}$ the channel fitted to the block with $k=0$ and
$\mathcal{E}_1$ that of a single layer, the prediction for $k$ layers
is
\begin{equation}
    \mathcal{E}_k = \mathcal{E}_1\circ
    \left(\mathcal{S}^{-1}\circ\mathcal{E}_1\right)^{k-1},
    \label{eq:composition_spam}
\end{equation}
with the ideal layers between consecutive factors. The
\emph{single-channel model} has the same form, but its layer channel
is fitted jointly to the data with $k=1$, 2 and 3. It is the best
description of the layer as a fixed channel, and therefore the fairest
test of whether a context is needed.

We evaluate the predictions through the expectation values of the
measured Pauli operators. For each setting, we compare the predicted
one-body expectation values $\langle\sigma_i\rangle$, and the
two-body ones $\langle\sigma_i\sigma_j\rangle$ on the pairs of each CZ
gate, with the measured ones. Even an exact model would show a mean
squared error equal to the shot-noise floor set by the number of shots, so we
report the mean squared error divided by this floor, where a value of
one corresponds to a perfect prediction. One-body values, averaged
over the twelve qubits with a CZ gate, are our main metric, since they
respond directly to single-qubit rotations and since the predictions
for the verification and correction datasets were fixed for them
before they were executed. Two-body values are sensitive in addition to
the conditional phases, which virtual $Z$ rotations cannot correct.

To follow how the coherent and incoherent parts of the error grow
with $k$, we also fit a general channel to every pair of qubits in
each block, without composing any model, and split its average gate
infidelity into an incoherent part and a coherent part through its
polar decomposition, as in Ref.~\cite{PerezUribe2026}
(Appendix~\ref{app:pairs}). The same pair channels give the $Z$ phase
of each qubit and the conditional phase of each pair without composing
any model, which we use where a quantity must not depend on the
context model, such as the time scale of Sec.~\ref{subsec:res_timescale}.

\subsection{Context-aware virtual $Z$ corrections}
\label{subsec:correction_protocol}

The correction cancels, layer by layer, the rotation about $Z$ that
the context model assigns to each qubit. After every CZ gate of a
sequence, we add a virtual rotation $R_Z(-\phi_i^c)$ on both qubits of
the pair, where $\phi_i^c$ is the rotation of qubit $i$ in the context
$c$ of that layer, taken from the context model
(Sec.~\ref{subsec:learning}). It is the angle of the rotation
about $Z$ that best corrects the unitaries of that context, which
differs from their $Z$ component alone by less than the resolution of
our data, since their components about $X$ and $Y$ are small. The four
idle qubits are not corrected, and neither are the conditional phases,
which commute with every virtual rotation and therefore cannot be
cancelled by them. As a reference, we also apply the
correction that a calibration on isolated gates would give, with the
angle of the isolated context, $\phi_i^\text{iso}$, after every CZ gate
regardless of its context.

Since the rotations are virtual, they last no time and leave the
schedule of the circuit unchanged. We therefore add them to the
transpiled uncorrected circuits without transpiling them
again, so that the corrected circuits have exactly the gates and
timing of the circuits with which the angles were learned, and the
uncorrected ones are executed again in the same job as a reference
(Appendix~\ref{app:circuits}). We test the correction in two ways. In
the verification dataset, the angles were learned on the depth dataset,
about a month earlier and in a different calibration of the device. In
the correction dataset, they were learned on the first job and applied
in the second, minutes later and in the same calibration.

We fit the corrected blocks in the same way as the others, comparing
them with the ideal circuit $\mathrm{CZ}^k$ without the added
rotations, so that their effective angle is the error left after the
correction. Since virtual rotations commute with the CZ gates, this
angle must equal that of the uncorrected block minus the total angle
applied, which lets us tell a correction that fails from a device
that has changed since the angles were learned
(Appendix~\ref{app:circuits}).

The same property lets us evaluate other corrections without new
experiments. Using different angles amounts to an additional rotation
of the reference frame of each qubit by their difference, which can be
composed with the two-qubit channel fitted to each pair of a measured
uncorrected block (Appendix~\ref{app:pairs}). We validate this estimate
against the corrected blocks measured in the correction dataset, and
use it to compare the context-aware correction with corrections that
ignore or reuse the context: the rotation of an isolated layer after
every gate; a periodic correction, with the angle per layer taken from
a sequence of fixed length $K$; a hybrid correction, which measures
again only the isolated rotation and keeps the context-dependent part
learned in an earlier calibration; and the full context model of an
earlier calibration. Two bounds frame these comparisons: the best
virtual $Z$ correction for each qubit, fitted to the measured block
itself, and the same correction with the conditional phases of the
pairs also removed, which no virtual rotation can achieve. The
predictions of the context model for the measured corrected blocks were
computed before each dataset was executed, in the correction dataset
both with and without the conditional phases
(Appendix~\ref{app:prereg}).

\section{The context effect}
\label{sec:context}

\subsection{The coherent error of a CZ gate depends on its temporal context}
\label{subsec:res_context}

\begin{figure*}[t]
\centering

\includegraphics[width=\textwidth]{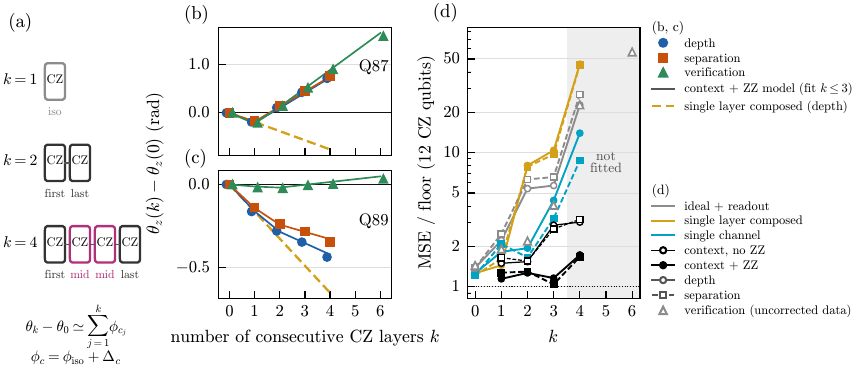}
\caption{Context dependence of the coherent error of
Layer~B$_\text{odd}$. (a)~Temporal contexts of a layer: isolated
($k=1$), and first, intermediate and last in a sequence of $k\geq2$
layers. The rotation of each layer is $\phi_c=\phi_\text{iso}+\Delta_c$,
and the accumulated rotation is the sum over the layers. (b,~c)~Rotation
about $Z$ accumulated after $k$ layers, $\theta_z(k)-\theta_z(0)$, by
Q87 (b) and Q89 (c), fitted independently to each block of the depth,
separation and verification datasets. Solid lines: prediction of the
context model with conditional phases of each dataset, fitted to the
blocks with $k\leq3$. Dashed line: prediction of the composed
single-layer model of the depth dataset, which ignores the context.
Error bars, from a bootstrap over the settings, are smaller than the
markers. (d)~Mean squared error of the one-body expectation values of
the twelve qubits with a CZ gate, relative to the shot-noise floor, for
the ideal circuit with readout errors, the composed single-layer model,
the single-channel model and the context model without (open markers)
and with (filled markers) conditional phases, in the depth (solid
lines) and separation (dashed lines) datasets, and for the ideal
circuit in the uncorrected blocks of the verification dataset
(triangles). Shaded region: blocks not used to fit the context and
single-channel models; the composed single-layer model is fitted to
$k=1$ only.}

\label{fig:context}
\end{figure*}

Composing a model of a single layer fails to predict repeated layers,
and the failure lies in its coherent part. Figures~\ref{fig:context}(b) and~(c) show the rotation about $Z$ accumulated by Q87 and Q89 after $k$
layers, fitted independently to the data of each block. In the depth
dataset, a single layer rotates Q87 by $-190\pm9$~mrad, so a composed
single-layer model predicts about $-190$~mrad per additional layer,
whereas the data show the opposite sign, with an accumulated angle of
$+717\pm9$~mrad at $k=4$. As a result, the composed single-layer model
predicts the circuits with $k\geq2$ worse than the ideal circuit, and
increasingly so with $k$ [Fig.~\ref{fig:context}(d)]: at $k=4$, its
mean squared error for one-body expectation values is 46.5 times the
shot-noise floor, against 22.7 for the ideal circuit.

The angles follow a simple pattern, which the context model of
Sec.~\ref{subsec:learning} captures. We write the rotation of a qubit
in a layer of context $c$ as $\phi_c=\phi_\text{iso}+\Delta_c$, where
$\phi_\text{iso}$ is that of an isolated layer and $\Delta_c$ the part
that depends on the neighboring gates. For Q87 in the depth dataset,
$\phi_\text{iso}=-199\pm4$~mrad, while an intermediate layer, with CZ
gates immediately before and after it, adds
$\Delta_\text{mid}=+517\pm12$~mrad, so that it rotates the qubit by
$+318$~mrad.

The first and last layers, with a CZ gate on one side
only, rotate it by about $+50$~mrad each. The intermediate junctions,
which determine $\Delta_\text{mid}$, are free of the scheduling gaps
that affect a small fraction of the first and last junctions
(Appendix~\ref{app:gaps}). Q87 is the extreme case: in the other
qubits, $|\Delta_\text{mid}|$ is at most about 100~mrad
[Fig.~\ref{fig:stability}(b)], and we discuss which of them have a
significant context dependence in Sec.~\ref{subsec:res_stability}.

Fitted to the blocks with $k\leq3$, the context model predicts the
block with $k=4$, which it has not seen, with a mean squared error of
1.7 times the floor in both the depth and separation datasets, against
22.7 and 27.2 for the ideal circuit and 46.5 and 45.7 for the composed
single-layer model. It thus removes about 97\% of the excess of the
ideal circuit over the floor. Without the conditional phases, it gives
3.0 and 3.2, close to the 2.75 obtained by fitting a channel of the
same single-qubit form directly to the depth data, so the conditional
phases account for most of what a single-qubit description leaves; we
return to them in Sec.~\ref{subsec:res_zz}. The model predicts the accumulated angles at $k=4$ with a root mean
square error of 24 and 21~mrad over the twelve qubits with a CZ gate in
the depth and separation datasets, with eleven of the twelve within two
standard deviations, against accumulated angles of up to 0.77~rad. In
the verification dataset, it predicts the angles at $k=4$ and 6 with
root mean square errors of 16 and 52~mrad, for accumulated angles of
Q87 of 0.91 and 1.59~rad. Over the twelve qubits, the deviations give
$p=0.025$, 0.045 and 0.58 at $k=4$ in the three datasets and $p=0.021$
at $k=6$, none significant once the four comparisons are taken into
account. At $k=6$, two layers beyond the data used to fit the model,
the largest deviation is that of Q87, whose accumulated angle it
overestimates by $133\pm37$~mrad, as expected from the decrease of its
rotation per layer discussed below.

The context is essential to this prediction, and not only the fact
that the model is fitted to deeper circuits.
We compare models of the same form, without conditional phases. A
single channel per
layer, fitted jointly to the data with $k=1$, 2
and 3, with the errors of state preparation and measurement composed
as in Eq.~\eqref{eq:composition_spam}, cannot reproduce a rotation of
Q87 of $-190$~mrad after one layer and of $+110$~mrad after two,
whatever the weight given to each depth. Fitted to these data, it
predicts the angles at $k=4$ with a root mean square error of 212 and
149~mrad in the depth and separation datasets, against 21 and 19~mrad
for the context model, and the one-body expectation values with 14.0
and 8.7 times the floor, against 3.0 and 3.2. Already within the data
used to fit it, the context model is preferred by a difference in
log-likelihood of more than 2800, for 272 additional parameters.

The context model assumes that a layer remembers only its immediate
neighbors, so that every intermediate layer adds the same rotation
wherever it lies in the sequence. Going from $k=2$ to 3, and from 3 to
4, adds one intermediate layer each time, so the two increments
$\theta_3-\theta_2$ and $\theta_4-\theta_3$ must be equal. In the depth and separation datasets they are, within their
uncertainties, for every qubit ($p=0.31$ and 0.37 over the twelve
qubits with a CZ gate, with no qubit beyond 1.7 standard deviations).

The verification and correction datasets extend this test to $k=6$,
which we carry out with the $Z$ phases of the pair channels, without
any model. The increments per layer of Q87 from $k=2$ to 3 and from 3
to 4 agree, $+384\pm12$ and $+383\pm9$~mrad in the verification dataset
and $+376\pm9$ and $+378\pm11$~mrad in the correction dataset, but that
from 4 to 6 is about 10\% smaller in both, $+341\pm6$ and
$+346\pm4$~mrad per layer. Combining the two datasets, the increment of
Q87 decreases by $4.3\pm0.7$\% per layer, which no other qubit shows
significantly. These tests do not distinguish a memory of the immediate neighbors
from one that reaches the second neighbors. In any sequence, the pairs
of layers two positions apart are as many as the intermediate layers,
so a memory of this range is absorbed exactly by the intermediate
channel and leaves the predictions unchanged
(Appendix~\ref{app:identifiability}). It shows instead in the
comparison of the two context-dependent terms. If each junction added
its rotation independently of the others, an intermediate layer, with
two junctions, would add as much as a first and a last layer together,
$\Delta_\text{mid}=\Delta_\text{fl}$. Q87 satisfies this to within 4
to 8\%, a difference of the size expected from the scheduling gaps,
which affect only the first and last junctions
(Appendix~\ref{app:gaps}). Q89 does not: in all four datasets in which
the context model can be fitted, its $\Delta_\text{fl}$ is about half
of its $\Delta_\text{mid}$, with a difference of $-42\pm17$~mrad in the
correction dataset, which indicates either a contribution of the
second neighbors or junctions that do not add independently. Since the
model fitted with $k\leq3$ predicts the block with $k=4$, any memory
beyond the second neighbors is below the resolution of the data up to
four layers. Beyond, Q87 shows a slow decrease of its rotation per
layer, which a memory of the neighboring layers alone does not
describe, and which we discuss in Sec.~\ref{subsec:disc_mechanism}.
Its effect on the prediction is inexpensive: at $k=6$, it accounts for about
three quarters of the difference between the context-aware correction
and the best virtual $Z$ correction (Sec.~\ref{subsec:res_samecal}).

\subsection{The conditional phase also depends on the context}
\label{subsec:res_zz}

The single-qubit rotations are not the only part of the error that
depends on the context. For the pair Q87--Q88, an isolated gate has a
$ZZ$ phase $\gamma_\text{iso}=-42\pm2$~mrad in the depth dataset, close
to the $-47$~mrad found for the same pair in
Ref.~\cite{PerezUribe2026}, but an intermediate gate adds
$\Delta^{ZZ}_\text{mid}=+133\pm7$~mrad, so that, as for the rotation of
Q87, the phase changes sign within a sequence. The first and last
gates together add $\Delta^{ZZ}_\text{fl}=+129\pm8$~mrad. The separation
dataset gives the same values, $-42\pm3$, $+127\pm9$ and
$+130\pm10$~mrad, and the verification dataset larger ones, $-67\pm5$,
$+166\pm10$ and $+152\pm10$~mrad. The pair channels, fitted to each
block without any model, give the same values within one standard
deviation. In terms of the conditional phase, $2\gamma$, an
intermediate gate of this pair thus has an error of about $+0.18$~rad
in the depth dataset, against $-0.08$~rad for an isolated one. The correction dataset, in a later calibration, gives the same values
as the verification dataset, $-64\pm5$, $+160\pm10$ and
$+158\pm11$~mrad. Among the other pairs, only Q91--Q92 shows a
consistent effect, with $\Delta^{ZZ}_\text{mid}$ of $-35\pm7$,
$-44\pm7$, $-28\pm9$ and $-15\pm8$~mrad in the four datasets, and in
zone~2 no pair shows a context-dependent conditional phase beyond 2.3
standard deviations.

The pattern of the single-qubit rotations repeats in other respects.
The phase added per intermediate layer is constant within the
resolution: from the pair channels, the increments per layer of the
$ZZ$ phase of Q87--Q88 are $+97\pm7$, $+99\pm8$ and $+88\pm4$~mrad from
$k=2$ to 3, from 3 to 4 and from 4 to 6 in the verification dataset,
and $+97\pm7$, $+83\pm9$ and $+90\pm4$~mrad in the correction dataset,
with no significant trend ($-3\pm2$\% per layer). Recalibrations
changed the isolated part more than the context-dependent one: between
the separation and verification datasets, $\gamma_\text{iso}$ changed from $-34$ to $+3$~mrad in Q89--Q90, and remained at
$0\pm6$~mrad in the correction dataset, and from $+54$ to $-3$~mrad in
Q91--Q92, while $\Delta^{ZZ}_\text{mid}$ of Q87--Q88 changed by about
30\%. The context model with conditional phases also predicts them in
circuits it has not seen: learned on the first job of the correction
dataset, it predicts the $ZZ$ phase of Q87--Q88 measured in the second
job at $k=4$ and 6 within $-12\pm13$ and $-23\pm19$~mrad.

These phases have two consequences. They are needed to describe the
data, since without them the context model predicts the block with
$k=4$ with 3.0 instead of 1.7 times the floor
(Sec.~\ref{subsec:res_context}). And since a $Z\otimes Z$ rotation
commutes with every single-qubit rotation about $Z$, no virtual $Z$
correction can cancel them, so they set the limit of the correction
(Sec.~\ref{subsec:res_samecal}).

\subsection{Stability across calibrations}
\label{subsec:res_stability}

The five datasets span six weeks and five calibrations of the device:
the control, depth and separation datasets within three days in
October, the verification dataset a month later, and the correction
dataset five days after it.

The rotation of an intermediate layer of Q87, $(\theta_4-\theta_2)/2$, is $+299\pm11$,
$+308\pm10$ and $+318\pm12$~mrad in the control, depth and separation
datasets, whose settings and calibrations differ, and about
$+390$~mrad in the verification dataset. The effect is therefore not
a feature of one calibration, but its size can change.

\begin{figure}[t]
\centering

\includegraphics[width=\columnwidth]{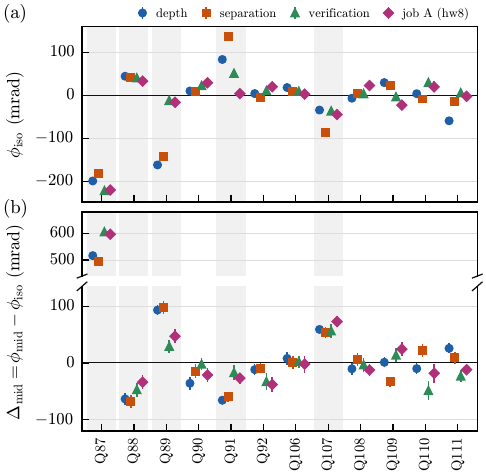}
\caption{Decomposition of the rotation per layer of the twelve qubits
with a CZ gate, $\phi_c=\phi_\text{iso}+\Delta_c$,
in the depth, separation and verification datasets and in the first
job of the correction dataset (zone~1). (a)~Rotation of an isolated
layer, $\phi_\text{iso}$. (b)~Additional rotation of an intermediate
layer, $\Delta_\text{mid}=\phi_\text{mid}-\phi_\text{iso}$, with a
broken axis for Q87. Shaded: the five qubits whose $\Delta_\text{mid}$
differs from zero by more than three standard deviations in its
weighted mean and in at least two datasets, with the same sign in all
four. Error bars come from a bootstrap over the settings of each
dataset; for Q89 in the separation dataset, from exact refits
(Appendix~\ref{app:fit}).}

\label{fig:stability}
\end{figure}

The decomposition $\phi_c=\phi_\text{iso}+\Delta_c$ shows which part of
the error changes. Figure~\ref{fig:stability} shows $\phi_\text{iso}$
and $\Delta_\text{mid}$ for the twelve qubits with a CZ gate in the
four datasets in which the context model can be fitted. The
context-independent part, $\phi_\text{iso}$, changes significantly
between calibrations ($p<0.01$) in eight of the twelve qubits, and by
large amounts: from $-162$ to $-142$, $-12$ and $-16$~mrad for Q89,
from $-59$ to $-15$, $+6$ and $-2$~mrad for Q111, and from $-34$ to
$-88$ and back to $-37$ and $-45$~mrad for Q107. The context-dependent
part is more stable. $\Delta_\text{mid}$ differs from zero by more than
three standard deviations, both in its weighted mean and in at least
two of the four datasets, in five qubits, Q87, Q88, Q89, Q91 and Q107,
and keeps its sign in all four datasets in each of them;
$\Delta_\text{fl}$ does so in the same five qubits. Q87 is the extreme
case, with $\Delta_\text{mid}=+517\pm12$, $+493\pm11$, $+606\pm14$ and
$+597\pm12$~mrad; in the other four qubits, $|\Delta_\text{mid}|$ is
between 50 and 70~mrad on average. Q107 shows the separation between
the two parts most clearly: its $\phi_\text{iso}$ changes with
$\chi^2=113$ for three degrees of freedom, while its
$\Delta_\text{mid}$ remains within its uncertainties ($p=0.49$).

The context-dependent part is not entirely fixed, however. Its changes
are significant in six qubits, though with $\chi^2$ of at most 63,
against up to 514 for $\phi_\text{iso}$. In Q87, $\Delta_\text{mid}$
differs by $24\pm16$~mrad between the depth and separation datasets,
three days apart, and is 15 to 23\% larger in the verification and correction datasets,
a month later. In Q89, it decreased from $+93$ and
$+98$ to $+29$~mrad while $\phi_\text{iso}$ decreased from $-162$ to
$-12$~mrad, so the two parts can change together. The device properties
reported for each calibration show that the CZ gates were recalibrated
between the separation and verification datasets. The median reported
error of the CZ gates of the region decreased, from $1.8\times10^{-3}$
to $1.3\times10^{-3}$, but that of the gate Q87--Q88 increased, from
$5.8\times10^{-3}$ to $7.3\times10^{-3}$, three to six times the median
in every calibration. These properties do not include the single-qubit
phases of the gates, so they do not tell what changed in them. The
practical consequence, which we test in Sec.~\ref{sec:correction}, is
that a correction of the context dependence learned in one calibration
carries over to another only in part, even if its context-independent
part is measured again.

\subsection{Generality}
\label{subsec:res_generality}

To test whether the context dependence is specific to these qubits,
the correction dataset applies the same layer at the same time in
zone~2 (Sec.~\ref{subsec:device}). There, no qubit shows an effect
comparable to that of Q87. $\Delta_\text{mid}$ exceeds three standard
deviations only in Q41 and Q45, with $+40\pm11$ and $+43\pm12$~mrad,
and Q22 reaches $-44\pm15$~mrad, values similar to the moderate effects
of Q88, Q89, Q91 and Q107 in zone~1. Q25, which takes the place of
Q87, gives $+5\pm13$~mrad, while Q87, measured in the same job, gives
$+597\pm12$~mrad. The large effect of Q87 is therefore a property of
the physical qubit or of its pair, not of its position in the layer.
Context effects of tens of milliradians, on the other hand, are
common, and they matter: the context-aware correction removes more than
half of the error above the floor in zone~2, although no qubit there
has a large effect (Sec.~\ref{subsec:res_others}).

The gate of zone~2 in the place of Q87--Q88 also has an ordinary
reported error, $2.2\times10^{-3}$, whereas that of Q87--Q88,
$7.6\times10^{-3}$, is four to seven times that of the other gates of
zone~1; no gate of zone~2 stands out in this way. Executing the two
zones at the same time does not change the rotations of zone~1:
compared with a block in which only zone~1 executes the layer, the angles of its sixteen qubits at $k=4$ differ with $\chi^2=18.3$
for 16 degrees of freedom ($p=0.31$), the criterion registered before
the experiment, with no qubit beyond 2.2 standard deviations. The expectation values of the two blocks differ by
about twice the shot-noise floor, however, a difference that does not
appear in the rotations about $Z$ and whose origin we do not identify.
The idle qubits, without CZ gates, are not entirely free of context
effects either: Q40, in zone~2, a neighbor of Q41, has
$\Delta_\text{mid}=-44\pm12$~mrad, significant after correcting for
the comparisons over all idle qubits, and Q86 and Q98, neighbors of
Q87 and of Q91 and Q111, reach $-30\pm11$ and $-23\pm9$~mrad in the
correction dataset, although these do not survive the correction.

The verification dataset tests a second layer in zone~1,
Layer~B$_\text{even}$, which acts on the pairs Q86--Q87, Q88--Q89,
Q90--Q91, Q107--Q108, Q109--Q110 and Q111--Q112, applied once and four
times with the gates of each pair following each other without any
gap.

With these two depths, the context dependence can be measured
through the average additional rotation per junction,
\begin{equation}
    u = \frac{[\theta(4)-\theta(0)]-4[\theta(1)-\theta(0)]}{3},
    \label{eq:junction_angle}
\end{equation}
which vanishes if every layer rotates the qubit by the same angle as
an isolated one, and equals $(\Delta_\text{fl}+2\Delta_\text{mid})/3$
in the context model. For Layer~B$_\text{odd}$ in the same dataset,
Q87 gives $u=+589\pm20$~mrad.

In Layer~B$_\text{even}$, Q87 also shows a context dependence, with
$u=+149\pm15$~mrad, ten standard deviations from zero, although it is
now paired with Q86 instead of Q88. The effect of Q87 is therefore not
a property of the pair Q87--Q88 alone, but it depends on the partner:
it is four times larger with Q88. In Layer~B$_\text{odd}$, the
measured $u$ of Q87 agrees within $1.7$ standard deviations with the
value predicted by the context model fitted with $k\leq3$,
$(\Delta_\text{fl}+2\Delta_\text{mid})/3=+605\pm21$~mrad. The second
largest effect in Layer~B$_\text{even}$ is that of Q111, with
$u=+60\pm13$~mrad, against $-27\pm11$~mrad in Layer~B$_\text{odd}$.
Its partner in Layer~B$_\text{even}$, Q112, had a relaxation time of
15~$\mu$s in this calibration, against more than 200~$\mu$s in the
previous ones, probably because of a coupling to a two-level defect,
so we cannot tell whether this effect belongs to the pair or to the
degraded state of Q112. Beyond these two qubits, both layers show
small context effects spread over several qubits: without Q87 and
Q111, the junction angles of Layer~B$_\text{even}$ are not compatible
with zero ($p=6\times10^{-5}$), although none exceeds three standard
deviations, with values of 20 to 40~mrad in Q88, Q89, Q109 and Q112,
and the same holds for Layer~B$_\text{odd}$ without Q87
($p=3\times10^{-4}$). The uncertainties of Layer~B$_\text{even}$ are
dominated by the block with $k=1$, measured with 500 shots per setting
and weighted by $4/3$ in Eq.~\eqref{eq:junction_angle}, so a small
systematic error in it could contribute to these weaker effects.

These blocks also synchronize each pair separately, so that the gates
of Q109--Q110 fall out of step with those of their neighbors
(Appendix~\ref{app:gaps}), which could contribute to them as well.
Overall, the context effect of Layer~B$_\text{even}$ is smaller than
that of Layer~B$_\text{odd}$: at $k=4$, the mean squared error of the
ideal circuit for its twelve qubits with a CZ gate is 4.0 times the
floor with 500 shots per setting, which corresponds to about 7 with
1000 shots, against 22.7 for Layer~B$_\text{odd}$.

\section{Dynamics of the context effect}
\label{sec:dynamics}

\subsection{Time scale}
\label{subsec:res_timescale}

To measure how long a gate remembers its neighbors, we separate the
four layers of a sequence by an idle period $\tau$ and compare the
accumulated rotation with those of consecutive and of isolated layers.
We define
\begin{equation}
    f_4(\tau) = \frac{\theta(\tau) - 3\tau W - \theta(0)}
    {\theta_\text{iso} - \theta(0)},
    \label{eq:f4}
\end{equation}
where $\theta(\tau)$ is the rotation accumulated by four layers
separated by $\tau$, $\theta(0)$ that of four consecutive layers, and
$\theta_\text{iso}=\theta_0+4(\theta_1-\theta_0)$ that of four
isolated layers, from the blocks with $k=0$ and 1. In the verification
dataset, all these blocks have the same barriers around every layer, so
that they differ only in the gaps between the CZ gates. The term
$3\tau W$ removes the phase accumulated by the qubit during the three
idle periods, with $W$ the rotation per unit of time measured in a
block without CZ gates in which the qubits wait. By construction,
$f_4=0$ for consecutive layers and $f_4=1$ for isolated ones.

We compute all these angles from the pair channels
(Sec.~\ref{subsec:learning}), so that $f_4$ does not depend on the
context model, and apply the same definition to the conditional phase
of each pair, with its own idle rate $W_{ZZ}$. The fraction is
determined only where the difference $\theta_\text{iso}-\theta(0)$ is
large: for the $Z$ phase of Q87 in both datasets, with $-1639\pm37$ and
$-1435\pm33$~mrad, for the conditional phase of Q87--Q88, with
$-412\pm29$ and $-427\pm22$~mrad, and for the $Z$ phase of Q89 in the
separation dataset, with $-229\pm25$~mrad. For the other qubits and
pairs, or for Q89 in the verification dataset, where its context
dependence had almost vanished (Sec.~\ref{subsec:res_stability}), the
uncertainty of $f_4$ is too large.

\begin{figure*}[t]
\centering

\includegraphics[width=\textwidth]{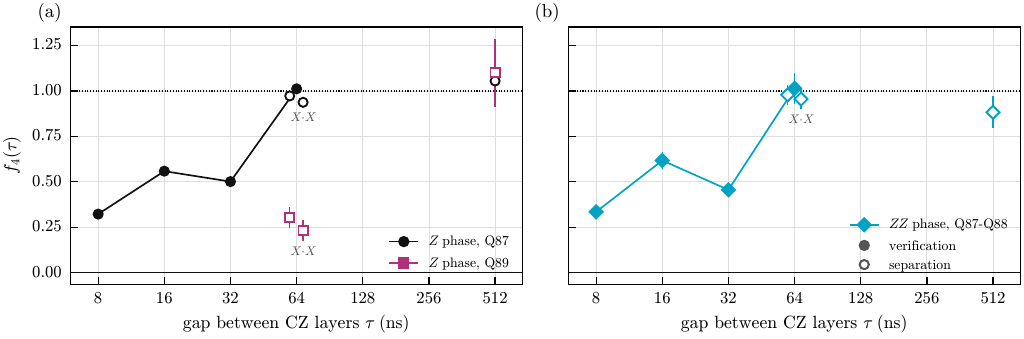}
\caption{Fraction $f_4$ of the context effect removed by separating
four consecutive layers by a gap $\tau$, Eq.~\eqref{eq:f4} ($f_4=0$
for consecutive layers, 1 for isolated ones), all from pair channels,
with the phase accumulated during the gaps subtracted ($W$ for the $Z$
phase, $W_{ZZ}$ for the conditional phase). (a)~$Z$ phase of Q87
(circles) and Q89 (squares); (b)~conditional phase of Q87--Q88.
Filled symbols: verification dataset ($\tau=8$, 16, 32 and 64~ns, idle
gaps); open symbols: separation dataset, with two points at 64~ns
(left: idle gap; right, labelled $X\cdot X$: gap filled by two $X$
gates) and one at 512~ns. Q89 is shown only for the separation
dataset: in the verification dataset its context effect had almost
vanished after a recalibration, so its $f_4$ is undetermined. Error
bars: paired bootstrap over the settings.}

\label{fig:timescale}
\end{figure*}

Figure~\ref{fig:timescale} shows the results. For Q87, a gap of 8~ns
already removes a third of the context effect, with $f_4=0.32\pm0.01$,
and a gap of 64~ns removes all of it, with $f_4=1.01\pm0.03$ in the
verification dataset and $0.97\pm0.02$ in the separation dataset, a
month earlier. Filling the gap of 64~ns with two $X$ gates instead of
leaving it idle gives $0.94\pm0.03$, close to the idle gap, so it is
mostly the time between the CZ gates, and not the absence of pulses,
that matters. Between 8 and 64~ns, $f_4$ does not grow monotonically:
it reaches $0.56\pm0.01$ at 16~ns and falls to $0.50\pm0.01$ at 32~ns.
The difference, $0.057\pm0.007$ with a paired bootstrap, is eight
standard deviations from zero. The conditional phase of Q87--Q88
follows the same time scale, with the same dip
[Fig.~\ref{fig:timescale}(b)]: $f_4=0.34\pm0.04$, $0.62\pm0.05$,
$0.46\pm0.04$ and $1.01\pm0.09$ at 8, 16, 32 and 64~ns, with a
difference of $0.16\pm0.03$ between 16 and 32~ns. The decay is
therefore not monotonic, in both phases, although we observed it in a
single calibration. The time scale is not the same for every
qubit. Q89, in the separation dataset, keeps most of its context
effect with a gap of 64~ns, with $f_4=0.30\pm0.06$ when idle and
$0.23\pm0.06$ with two $X$ gates, and behaves as isolated only with a
gap of 512~ns, with $f_4=1.10\pm0.19$. Q87, at 512~ns, gives
$1.06\pm0.04$. The memory of a CZ gate therefore lasts less than 64~ns
for Q87, comparable to the duration of the gate itself, 68~ns, but
longer than 64~ns for Q89. Subtracting the idle phase changes $f_4$ by
less than 0.01 for gaps of up to 64~ns; at 512~ns, without it, Q87 and
Q87--Q88 give $0.98\pm0.03$ and $0.92\pm0.05$.

Two internal checks support these measurements. The sequence of four
consecutive layers with barriers around every layer, which has no
scheduling gaps, gives for Q87 an accumulated rotation within 9~mrad
of the uncorrected sequence of four layers, whose first or last
junction has a gap in a few percent of the circuits
(Appendix~\ref{app:gaps}), so these gaps do not affect the angles. The
barriers around a single layer, on the other hand, change its rotation
from $-214$ to $-187$~mrad, which is why the isolated reference of
Eq.~\eqref{eq:f4} uses blocks with the same barriers as the separated
sequences.

\subsection{Where the phase is acquired}
\label{subsec:res_echo}

The time scale shows that the context effect needs two gates close in
time, but not which of the two acquires the additional phase. We can
write the additional rotation of a junction between two consecutive
layers as $s=a+b$, where $a$ is acquired during the first layer,
because another one follows it, and $b$ during the second, because
another one precedes it. A model of the tails left by a flux pulse
would put all of it in $b$, and a precompensation of the following
pulse in $a$. No sequence of CZ gates alone can separate them: in any
arrangement of layers and gaps, the number of layers followed by
another one equals the number preceded by one, so only the sum $a+b$
enters the accumulated rotation (Appendix~\ref{app:echo}).

An $X$ gate between the two layers breaks this symmetry, since it
inverts the sign of every rotation about $Z$ applied before it relative
to those applied after it. $X$ gates between repetitions of CZ gates have been used in benchmarks
to remove the first-order effect of single-qubit
phases~\cite{Debroy2023}; here we use the same property to localize
them. In the second job of the correction dataset,
we compare two layers separated by an $X$ gate on every qubit with a CZ
gate with the same two layers separated by an idle gap of the same
duration, 32~ns. Control blocks with a single layer, with the $X$ gate
alone, and with the $X$ gate after or before a single layer measure the
rotation of the $X$ gates themselves and the errors of state
preparation and measurement. A double difference of these blocks gives
the contrast $D=b-a$, and the block with the idle gap gives $s=a+b$
(Appendix~\ref{app:echo}). Since the two layers are 32~ns apart, $s$ is
the junction term of separated layers, smaller than that of
consecutive ones: the time scale of Sec.~\ref{subsec:res_timescale},
measured in the verification dataset, predicts
$s=[1-f_4(32~\text{ns})]\,\Delta_\text{fl}=+287\pm12$~mrad for Q87,
and we measure $+273\pm21$~mrad. Since the $X$ gates act on both qubits
of a pair, they leave the conditional phase unchanged, which the data
confirm: it differs between the two blocks by $0\pm10$~mrad. A control
in which the $X$ gate sits in the middle of a gap of 512~ns, long
enough for the effect to decay, gives $+3\pm14$~mrad, consistent with
zero.

For Q87, the only qubit with an effect large enough for this test, we
find $D=+314\pm18$~mrad, so that $a=-21\pm14$~mrad and
$b=+293\pm14$~mrad, and $\kappa=D/s=1.15\pm0.11$, where $\kappa=1$
means that all the phase is acquired during the second layer and
$\kappa=-1$ during the first. The additional phase is therefore
acquired during the gate that follows another one, as expected if the
first gate leaves a transient that the second inherits. Without the
conditional phases in the model, the result is $\kappa=1.12\pm0.14$.

The test and its decision rule were fixed before the experiment;
the registered rule, which did not include the uncertainty of $s$,
classifies this result as model-dependent, as we discuss in
Appendix~\ref{app:prereg}.

\subsection{Accumulation of coherent errors with depth}
\label{subsec:res_depth}

\begin{figure}[t]
\centering
\includegraphics[width=\columnwidth]{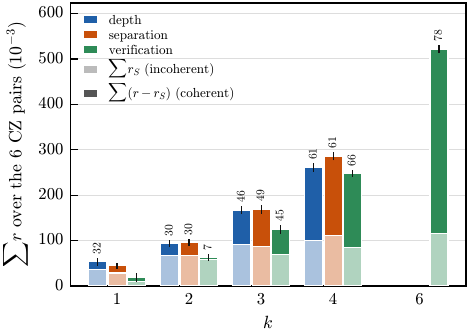}
\caption{Average gate infidelity of Layer~B$_\text{odd}$ repeated $k$
times, summed over its six pairs and split into its incoherent part
$\sum r_S$ (light) and its coherent part $\sum(r-r_S)$ (dark), after
removing the errors of state preparation and measurement, in the
depth, separation and verification datasets. The numbers give the
coherent fraction in percent. It is not shown for $k=1$ in the
separation and verification datasets, where the infidelity left after
removing state preparation and measurement is too small to determine
it. Error bars: one standard deviation over 500 bootstrap replicas of
the settings, paired across blocks (Appendix~\ref{app:pairs}).}
\label{fig:depth}
\end{figure}

The context effect changes how the balance between coherent and
incoherent errors evolves with depth. To measure this balance without
relying on any composed model, we fit a general channel to every pair
of qubits in each block, remove the errors of state preparation and
measurement with the block without CZ gates, and split its average gate
infidelity $r$ into its incoherent part $r_S$ and its coherent part
$r-r_S$ (Appendix~\ref{app:pairs}). Figure~\ref{fig:depth} shows both
parts summed over the six pairs of the layer.

The coherent fraction of the infidelity, $\sum(r-r_S)/\sum r$, is
$32\pm4$ and $30\pm3$\% for $k=1$ and 2 in the depth dataset, and grows
to $46\pm2$ and $61\pm2$\% for $k=3$ and 4. The separation dataset
gives $30\pm3$, $49\pm3$ and $61\pm2$\% for $k=2$ to 4, and the
verification dataset $45\pm3$ and $66\pm2$\% for $k=3$ and 4 and
$78\pm1$\% for $k=6$. For $k=1$, the removal of state preparation and
measurement leaves too small an infidelity in these two datasets to
determine its fraction. Coherent errors, a minority of the infidelity
of a single layer, thus become most of it after four repetitions, in
three calibrations, and more than three quarters of it after six.

The fraction does not grow from one layer to two, although the total
infidelity does. At $k=2$ it lies $9\pm3$ points below the average of
its neighbors in the depth dataset, and $41\pm8$ points below in the
verification dataset, where it drops to $7\pm2$\%, almost entirely
from the pair Q87--Q88. This dip is a consequence of the temporal
context. The first and last layers of a pair partly compensate each
other: Q87, for instance, is rotated by $-190$~mrad after one layer and
by only $+110$~mrad after two in the depth dataset, relative to $k=0$,
and by $-209$ and $+140$~mrad in the verification dataset, where the
other pairs, Q89--Q90 among them, had lost most of their coherent
error. From $k=3$ onwards, the intermediate layers add their rotations
with the same sign, and the coherent infidelity follows the square of
the accumulated angle: in the pair Q87--Q88, it grows between $k=3$
and 4 by factors of $2.61\pm0.16$, $2.65\pm0.10$ and $2.97\pm0.09$ in
the three datasets, against $(717/429)^2=2.8$, $(769/454)^2=2.9$ and
$(907/520)^2=3.0$ for the angle of Q87.

The incoherent part grows more slowly. Summed over the six pairs,
$r_S$ is 36, 66, 91 and $101\times10^{-3}$ for $k=1$ to 4 in the depth
dataset, 67, 86 and $110\times10^{-3}$ for $k=2$ to 4 in the separation
dataset, and 58, 68, 84 and $116\times10^{-3}$ for $k=2$, 3, 4 and 6
in the verification dataset, with uncertainties of 7 to
$10\times10^{-3}$. Between $k=3$ and 4, that of the pair Q87--Q88 does
not change within its uncertainty, while its coherent part grows by a
factor of about 2.6 to 3. The data fix the coherent part much better
than the incoherent one, with uncertainties of 0.7 to $5\times10^{-3}$ on
its sum, so the growth of the coherent fraction is driven by the
coherent part. These fractions are not affected by an error at
initialization: including it changes them by at most two points.

A single-layer model misses this growth entirely. Composed $k$ times,
it accumulates for Q87 rotations of the sign of an isolated layer,
the opposite of the measured one, so it predicts neither the size of
the coherent error at a given depth nor which qubits carry it.
Layer~B$_\text{odd}$ has the largest coherent errors of the three
layers studied in Ref.~\cite{PerezUribe2026}, and the growth would be
slower in a layer with smaller rotations. The context model, which
predicts the accumulated angles, also predicts the correction that
cancels them, which we test in Sec.~\ref{sec:correction}.

\section{Correction}
\label{sec:correction}

\subsection{Correction with angles learned a month earlier}
\label{subsec:res_correction}

The verification dataset tests the correction of
Sec.~\ref{subsec:correction_protocol} in hardware, with the angles of
the context model learned in the depth dataset, a month earlier and in
a different calibration.
Without correction, the mean squared error of the one-body
expectation values of the twelve qubits with a CZ gate, relative to the
ideal circuit, is 22.7 and 56.4 times the shot-noise floor for $k=4$ and
6. With the correction measured in hardware, using these month-old
angles, it falls to $9.2\pm0.8$ and $17.2\pm1.5$, by factors of 2.5 and
3.3, which removes $62\pm5$ and $71\pm4$\% of the error above the floor.
The predictions computed before the experiment with the
context model of the depth dataset under the assumption that the
device had not changed, were 2.0 and 3.2, that is, factors of 11 and
17. This section shows why the measured reduction is smaller, and
Sec.~\ref{subsec:res_samecal} how large it is when the angles are
learned in the same calibration.

The correction itself acts exactly as intended. A virtual rotation
only rotates the reference frame of the qubit, so the angle left after
the correction must equal that of the uncorrected block, measured in
the same job, minus the total angle applied
(Appendix~\ref{app:circuits}). For Q87 at $k=4$, for instance, the
uncorrected angle is $+907\pm10$~mrad and the correction applies
$+753$~mrad, so it should leave $+153$~mrad; the corrected block gives
$+147\pm10$~mrad. Over the twelve corrected qubits, the differences
between the two sides of this relation give $\chi^2=11.5$ and 13.8 for
12 degrees of freedom at $k=4$ and 6, with root mean square values of
8 and 11~mrad, for applied angles of up to 1.4~rad. The correction
reduces the accumulated angle of Q87 by factors of 6 and 9, from
$+907$ to $+147$~mrad at $k=4$ and from $+1593$ to $+177$~mrad at
$k=6$.

What remains comes from the change of the device. Learning the
context model again from the uncorrected blocks with $k\leq3$ of the
verification dataset, the residual angle of each qubit splits exactly
into two parts: the change of its angles between the two calibrations,
which would vanish if the device had not changed, and the error of the
context model learned in the same calibration. The first accounts for $96\pm2$\% of
the sum of the squared residuals at $k=4$, and $93\pm4$\% at $k=6$. It
dominates in Q89, Q109 and Q111, whose context-independent rotations
changed between the two calibrations
(Sec.~\ref{subsec:res_stability}), and in Q87, whose context effect grew by 17\%, from $+517$ to $+606$~mrad. In Q89, for instance, the correction removes about
$-410$~mrad of a rotation that the qubit no longer has, leaving
$+418$~mrad.

\subsection{Correction learned in the same calibration}
\label{subsec:res_samecal}

\begin{figure*}[t]
\centering
\includegraphics[width=\textwidth]{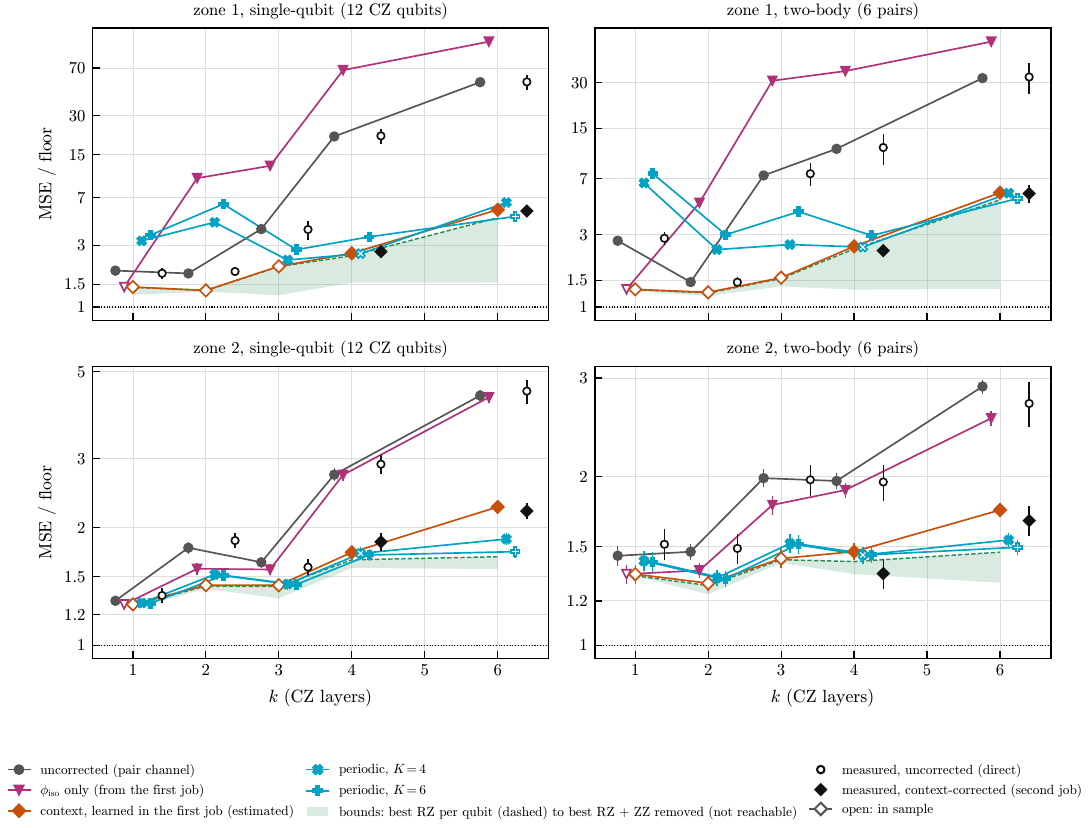}
\caption{Corrections in the correction dataset. Mean squared error,
relative to the shot-noise floor, versus the number of CZ layers $k$,
for the corrections evaluated with pair channels and a change of
reference frame ($k=1$ to 3: first job; $k=4$ and 6: second job).
Rows: zones~1 and~2; columns: one-body (twelve qubits with a CZ gate)
and two-body (six pairs) expectation values. Points of the same $k$ are
shifted horizontally for legibility: uncorrected $-0.24$, isolated
rotation only $-0.12$, context-aware 0, periodic with $K=4$ $+0.12$,
periodic with $K=6$ $+0.24$; measured values (black) are drawn at
$k+0.4$ (open circles: uncorrected; filled diamonds: context-aware
correction measured in the second job). Open symbols: in sample (the
correction was learned at that same $k$). Shaded band: from the best
virtual $Z$ correction per qubit (dashed upper edge) to the same with
the conditional phases also removed, which no virtual rotation can
achieve. Error bars: paired bootstrap over the settings.}
\label{fig:correction}
\end{figure*}

The correction dataset measures the correction with angles learned in
the same calibration: the context model is learned on the blocks with
$k\leq3$ of the first job, and its corrections are applied in the
second, executed minutes later. In zone~1, the mean squared error of
the one-body expectation values falls from $20.9\pm2.7$ and
$54.6\pm7.3$ times the floor without correction to $2.67\pm0.16$ and
$5.50\pm0.37$ with it, for $k=4$ and 6
[Fig.~\ref{fig:correction}]. The correction thus removes $91.6\pm1.2$
and $91.6\pm1.3$\% of the error above the floor, the same fraction at
both depths. For the two-body expectation values, it falls from
$11.2\pm2.6$ and $32.6\pm7.5$ to $2.35\pm0.22$ and $5.58\pm0.74$, a
reduction of $86.8\pm3.8$ and $85.5\pm4.6$\%.

What remains was predicted. We registered two predictions before the
second job: one with the context model with conditional phases, whose
uncorrected conditional phases remain after the correction, and one
with the context model without them. The first predicts $2.57\pm0.16$
and $5.91\pm0.53$ for the one-body values and $2.59\pm0.13$ and
$5.78\pm0.40$ for the two-body ones, all within one standard deviation
of the measured values. The second predicts $1.37\pm0.12$,
$1.87\pm0.43$, $1.26\pm0.08$ and $1.61\pm0.26$, and is excluded by 4.6
to 6.6 standard deviations. The estimate by a change of reference frame
from the uncorrected blocks of the same job
(Sec.~\ref{subsec:correction_protocol}) gives $2.60\pm0.08$ and
$5.63\pm0.16$ for the one-body values, and $2.50\pm0.09$ and
$5.64\pm0.13$ for the two-body ones, also within one standard deviation
of the measurement, which validates the estimates of
Sec.~\ref{subsec:res_others}.

The conditional phases set the limit of the correction. The best
virtual $Z$ correction for each qubit, fitted to the uncorrected block
itself, gives $2.48\pm0.08$ and $4.88\pm0.11$ for the one-body values:
the context-aware correction comes within 0.19 times the floor of it at
$k=4$, and within 0.75 at $k=6$, a difference of which the decrease of
the rotation per layer of Q87 accounts for about three quarters
(Sec.~\ref{subsec:res_context}). Removing in addition the conditional
phases of the pairs, which no virtual rotation can do, would bring the
error to $1.54\pm0.05$ and $1.55\pm0.06$, that is, remove 97 and 99\%
of the error above the floor. Most of what the correction leaves is
therefore the context-dependent conditional phase of
Sec.~\ref{subsec:res_zz}.

In zone~2, where no qubit has a large context effect
(Sec.~\ref{subsec:res_generality}), the error without correction is
smaller, $2.90\pm0.16$ and $4.46\pm0.31$ times the floor, and the
correction brings it to $1.84\pm0.09$ and $2.20\pm0.10$, removing
$56\pm6$ and $65\pm4$\% of the excess, and $64\pm10$ and $61\pm8$\% for
the two-body values. The registered predictions agree with these
values within one standard deviation, except for the one-body values
at $k=4$, $1.48\pm0.09$ against $1.84\pm0.09$ measured, a deviation of
2.7 standard deviations consistent with a small change of the device
between the two jobs.

\subsection{Corrections that ignore or reuse the context}
\label{subsec:res_others}

A correction that ignores the context makes the circuit worse than no
correction at all. In the verification dataset, we applied after every
CZ gate the rotation of an isolated layer, which is the correction that
a calibration of the gate on its own would give.
For Q87, an isolated layer rotated the qubit by $-199$~mrad in the
depth dataset, from which this correction was taken, so it adds
$+199$~mrad after every gate, but within a sequence the qubit rotates
in the opposite direction, by $+907$~mrad over four layers. The
correction therefore adds to the error instead of removing it, and the
accumulated angle grows to $+1695\pm11$~mrad, against $+1703$~mrad
expected from the uncorrected block. Over the twelve qubits, the mean
squared error at $k=4$ rises from 22.7 to 76.6 times the shot-noise
floor, more than three times the uncorrected value, as predicted before
the experiment, which gave 54 with the angles of the depth dataset. The
relation between corrected and uncorrected angles also holds for this
correction ($\chi^2=13.6$ for 12 degrees of freedom), so the increase is entirely due to the
angles applied.
In the correction dataset, with angles learned in the same
calibration, the same correction raises the error of zone~1, estimated with the pair channels, from
20.7 to 67.3 times the floor at $k=4$ (20.9 measured directly,
Sec.~\ref{subsec:res_samecal}), and leaves that of zone~2 unchanged,
2.7 times the floor with and without it (2.90 measured), where the context-aware
correction removes more than half of it.

The other common way of calibrating a gate without its context is to
repeat it: the angle per layer is taken as the average over a periodic
sequence, as in Floquet calibration~\cite{Neill2021},
$\phi=[\theta(K)-\theta(0)]/K$. In zone~1, it works at the depth used
to calibrate it and fails elsewhere, because it spreads evenly over
all layers a rotation that depends on the position of the layer. With
$K=4$, its error at $k=4$, $2.58\pm0.09$ times the floor, equals that
of the context-aware correction, but at $k=1$ and 2 it is worse than no
correction at all, 3.2 and 4.5 against 1.9 and 1.8, and at $k=6$ it
gives $6.40\pm0.15$ against $5.63\pm0.16$. Calibrating with $K=6$
instead moves the problem: it gives $5.00\pm0.13$ at $k=6$, better than
the context-aware correction, but $3.48\pm0.11$ at $k=4$. Compared at
depths that neither correction has seen, the context-aware correction
is better in every case in zone~1. In zone~2 it is not: the periodic
corrections match it at $k=4$ and remove 74 and 78\% of the excess at
$k=6$, against 62\% for the context-aware correction. There, the
context dependence is small, so spreading the rotation evenly costs
little, and the periodic angles are taken from the second job itself,
which avoids the change between the two jobs that limits a correction
learned on the first. The periodic correction is the best that can be done without modeling
the context. The context model improves on it at the depths it was not
calibrated on where the context effect is large, which is where a
correction is needed most.

\begin{figure}[t]
\centering
\includegraphics[width=\columnwidth]{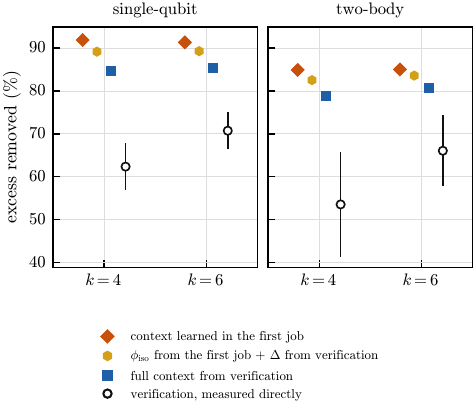}
\caption{Fraction of the error above the shot-noise floor removed,
(uncorrected $-$ corrected)/(uncorrected $-$ 1), at $k=4$ and 6, for
corrections learned in different calibrations. The first three points
are estimates on zone~1 of the correction dataset, by a change of
reference frame of the pair channels: context model learned in the
first job, isolated rotation from the first job with the
context-dependent terms of the verification dataset, and the full
context model of the verification dataset. The last point (open
circle) belongs to the verification dataset, where the corrected
circuits were measured directly with angles learned a month earlier in
the depth dataset. Error bars: paired bootstrap over the settings.}
\label{fig:transfer}
\end{figure}

Finally, a correction learned in an earlier calibration carries over
in part, and how much depends on how much the device has changed
[Fig.~\ref{fig:transfer}]. In zone~1 of the correction dataset, the
full context model of the verification dataset, five days earlier and
in a different calibration, removes 85\% of the error above the floor
at $k=4$ and 6, against 92\% with the model learned in the same
calibration. Measuring again only the isolated rotation, in the first
job, and keeping the context-dependent part of the verification
dataset recovers most of the difference, with 89\%, though still 9 to
12 standard deviations below the correction learned in the same
calibration, since the context-dependent part also changed
(Sec.~\ref{subsec:res_stability}). Between the depth and verification
datasets, a month apart and with a recalibration of the CZ gates in
between, the correction with month-old angles removed only 62 and 71\%
(Sec.~\ref{subsec:res_correction}).

\section{Discussion}
\label{sec:discussion}

\subsection{Origin of the effect}
\label{subsec:disc_mechanism}

Our data do not identify the origin of the context dependence, but
they are consistent with a simple hypothesis. In the processor we
used, fixed-frequency qubits are connected by tunable couplers, and a
CZ gate is performed by a flux pulse that moves the coupler away from
its idle point~\cite{Sung2021}. During the pulse, the frequencies of
the two qubits also shift, and the single-qubit phases that they
acquire are part of the calibration of the gate. Flux pulses, however,
are distorted by the filters and components of their control lines,
and leave tails that decay over tens of nanoseconds; as a result, the
action of a flux pulse can depend on the pulses applied before
it~\cite{Rol2020}. An isolated gate is followed by single-qubit gates,
during which its tail decays, and its effect is included in the
calibrated phases. A gate that follows another one starts while the
tail of the first has not decayed, so the coupler and the qubits
follow a different trajectory and acquire a different phase.

Our observations support this picture in several independent ways.
The echo test places the additional phase in the gate that follows
another one, with $b=+293\pm14$~mrad against $a=-21\pm14$~mrad for
Q87 (Sec.~\ref{subsec:res_echo}), as expected if the second gate
inherits the tail of the first, and not if the control anticipated
the next pulse. The effect disappears for Q87 when consecutive gates
are separated by 64~ns, a time comparable to the decay of such tails,
and filling the gap with $X$ gates, which act on the qubits and not on
the flux line of the coupler, leaves this time unchanged. The
single-qubit phase of Q87 and the conditional phase of Q87--Q88 follow
the same time scale, with the same dip between 16 and 32~ns
(Sec.~\ref{subsec:res_timescale}), which points to a common origin: a
different trajectory of the coupler changes at once the frequency
shifts of both qubits and their interaction. A response that
overshoots before decaying would explain this dip, and a slow
component of it the longer memory of Q89 and the decrease of the
rotation per layer of Q87 beyond four layers
(Sec.~\ref{subsec:res_context}).

The size of the effect points to particular gates rather than to the
device as a whole. It depends on the partner of Q87, four times larger
with Q88 than with Q86 (Sec.~\ref{subsec:res_generality}), which would
reflect the different couplers and lines of each pair. It belongs to
the physical qubits: the qubit that takes the place of Q87 in zone~2
shows a context effect of $+5\pm13$~mrad, against $+597\pm12$~mrad for
Q87 in the same job. And the gate Q87--Q88 is anomalous in the
properties reported by the manufacturer as well, with an error three
to six times the median of the region in every calibration
(Sec.~\ref{subsec:res_stability}). Executing a second region of the processor at the same time does not
change the rotations (Sec.~\ref{subsec:res_generality}).

Other explanations are less consistent with the data. A leakage of
population caused by the gates would not change sign with the context,
and the error added by the $X$ gates of the echo test bounds it
(Appendix~\ref{app:echo}). A heating of the control line by repeated
pulses could explain a slow drift, but not that the effect has opposite
signs for an isolated and an intermediate gate, nor that it vanishes
after 64~ns. Confirming the mechanism requires measurements at the
level of the pulses, such as the step response of the flux lines of
the couplers~\cite{Rol2020}, to which we had no access.

This places our results relative to previous work. That the action of
a flux pulse depends on the preceding ones is known at the level of the
pulses~\cite{Rol2020,Collodo2020,Li2025,Glaser2024,Song2026,Zhao2026},
including for the flux pulses of tunable couplers, where it was
identified as a source of coherent errors over repeated
gates~\cite{Collodo2020} and predistortion reduces the phase errors of
several layers of CZ gates~\cite{Li2025}. These works observe it and
correct it at the level of the pulses, on their own hardware. On processors of
frequency-tunable qubits, its effect on circuits has been mitigated by
short idle times~\cite{Morvan2024} and compensated by calibrating the
phases of each layer in the context of the other~\cite{Bao2025}. In the
processor we used, the qubits have fixed frequencies, so if the
mechanism is a memory of flux pulses it can only act through the
couplers, as in Ref.~\cite{Li2025}; our data are consistent with this
but do not establish it. What we add is a characterization of the
effect as it appears to the user of a cloud processor after its
calibration by the provider: its size, and its opposite signs for
isolated and intermediate gates, in both the single-qubit phases and
the conditional phase; its non-monotonic decay, within 64~ns for the most affected qubit and
over longer times for another; its acquisition in the gate
that follows another one; and its stability across calibrations and
regions of the device. And we show that its single-qubit part can be
removed by the user at compilation. Unlike the compiled calibration of
twirled cycles~\cite{CarignanDugas2023}, which corrects each cycle in
the context in which it is measured, this correction assigns a
different rotation to the same gate in each of its contexts. Its
conditional part requires a calibration of the kind of
Ref.~\cite{Bao2025}, which a user cannot perform.

\subsection{Consequences for noise models}
\label{subsec:disc_learning}

The unit that a noise model must describe is not a gate, but a gate in
its context. How much this matters depends on the size of the effect: where it is
small, as in zone~2, a periodic model learned at a suitable depth does
as well or better (Sec.~\ref{subsec:res_others}); where it is large,
as for Q87, a model without the context fails. Protocols that learn the noise of a layer from long
sequences of repetitions~\cite{Neill2021} measure, for most of the sequence, the error
of an intermediate layer, and assign it to every occurrence of the
layer. For Q87 in the verification dataset, that error is a rotation of
$+384$~mrad, while an isolated layer rotates the qubit by
$-222$~mrad: a model learned in one context predicts the opposite sign
in the other. Models learned from isolated layers, as in
Ref.~\cite{PerezUribe2026}, fail in the opposite way, and their
composition predicts deep circuits worse than the ideal circuit. The
same applies to error mitigation. A noise model for probabilistic
error cancellation learned without context misdescribes precisely the
coherent part of the error, which becomes most of the infidelity as
the circuit deepens, and techniques that amplify the noise by folding
gates place CZ gates back to back, which changes their context and
therefore the error that is amplified. Nor is the context limited to gates applied back to back. A gap of
32~ns, the duration of a single-qubit gate, removes only half of the context effect of Q87 ($f_4=0.50\pm0.01$), and a gap of 64~ns
leaves about 70\% of that of Q89 ($f_4=0.30\pm0.06$), so in circuits
that alternate layers of single-qubit gates and CZ gates, such as
Trotterized evolutions, consecutive CZ gates of a pair remain in each
other's context.
The context must include the conditional phase, which depends on it as
much as the single-qubit rotations do (Sec.~\ref{subsec:res_zz}).

Pauli twirling does not remove the problem, although it changes its
form. The twirled channel of a layer is well defined for a given
circuit structure, but it depends on that structure. Twirling inserts
physical single-qubit gates, of 32~ns each, between consecutive layers
in a fraction of its instances, so that the CZ gates of a pair are no
longer back to back in every instance. Given the time scale we
measure, a gap of this size already changes the error of Q87 by about
half of its context effect. The context of a gate in a twirled circuit
is therefore random, and the twirled channel is an average over
contexts that differs from that of an untwirled sequence and from
that of an isolated gate. A conditional phase is invariant under the
$X\otimes X$ elements of the twirl and becomes a stochastic $ZZ$
error, whose rate inherits its dependence on the context. Twirled noise
models therefore need the context too, with the gaps introduced by the
twirl as part of it. Twirling and correction are, on the other hand,
complementary: a correction applied first leaves less coherent error to
convert, and therefore a smaller stochastic error after twirling,
provided that the corrections are applied in the frame of the twirl,
immediately after every CZ gate, as noted for context-aware
compilation~\cite{Seif2024}.

The remedy is modest. Four channels per layer, learned from blocks of
at most three layers, predict sequences of up to six layers, so a
context model costs little more to learn than a model of a single
layer, and can be used wherever the context of each gate is known at
compilation time. Two limits apply. A memory that reaches the second
neighbors is absorbed by the intermediate channel without being
identified, although the comparison of its first, last and
intermediate terms reveals it, as for Q89. And beyond four layers, the
slow decrease of the rotation per layer of Q87 is not described by any
finite set of contexts.

\subsection{Consequences for calibration and compilation}
\label{subsec:disc_calibration}

A calibration of a gate measures it in a fixed context and compensates
the phases it finds there. It can therefore fix the rotation of the
gate in that context, but not the difference between contexts, which
is invisible to it. This holds for periodic calibrations as well: they fix the intermediate
context, and spread over every layer a rotation that depends on its
position, so that where the effect is large they fail at depths other
than the one used to calibrate them (Sec.~\ref{subsec:res_others}).
Where the effect is large, calibrating the gate on its own is not
neutral: the correction it implies makes circuits of four layers three
times worse than no correction at all (Sec.~\ref{subsec:res_others}).
Our data suggest instead a division of labor between the calibration of
the device and the compilation of circuits. The single-qubit part of
the context dependence can be removed by the compiler, as virtual $Z$
rotations that depend on the context of each gate, at no cost in the
execution of the circuit: with angles learned in the same calibration,
this removes 92\% of the error above the shot-noise floor, within 0.19
times the floor of the best virtual $Z$ correction at four layers.
These angles must be learned again after the device is recalibrated.
The context-dependent part was present with the same sign in all
calibrations, but it changed as well, and often together with the
context-independent one, so a correction learned five days earlier
removes 85\% instead of 92\%, and 89\% if only the isolated rotation
is measured again, while one learned a month earlier, across a
recalibration of the CZ gates, removes 62 to 71\%. With the context
model, learning the angles again takes three blocks of circuits with at
most three layers.

The conditional phase is beyond the reach of the compiler. Since it
commutes with every virtual rotation, its dependence on the context can
only be removed by acting on the gate itself: by correcting the
distortion of the flux pulses~\cite{Rol2020}, by calibrating the gate
in the context in which it is used~\cite{Bao2025}, or by separating consecutive gates, as short idle times after
two-qubit gates do for the settling of the qubit
frequencies~\cite{Morvan2024}.
A gap of 64~ns makes each gate of Q87 behave as isolated, so that a
calibration of the gate on its own would suffice, but it adds an idle
period whose dephasing is comparable to the error of the gate itself,
and it does not suffice for qubits with a longer memory, such as Q89.
Finally, the anomalous reported error of the gate Q87--Q88 suggests
that the gates whose reported errors stand out are the first
candidates for a large context effect, and in zone~2, where no gate stands out in this way, no qubit shows a
large effect either, although two regions do not establish a rule.

These results suggest a simple protocol for untwirled and twirled
circuits alike. After every calibration of the device, three blocks of
circuits with one, two and three layers, about 100 settings each,
suffice to learn the context model of a layer. The compiler then adds
after every CZ gate the virtual rotation of its context, which costs
nothing at execution and, placed immediately after the gate, remains
valid in the frame of a Pauli twirl. Twirling the corrected circuit
then converts what the correction cannot reach, the context-dependent
conditional phase and the residual errors, into stochastic noise,
which we expect to be smaller than that of the uncorrected circuit, and
whose rates must themselves be learned in the context in which the
gates are used. Calibrating the gate in isolation is no substitute for
the first step, and can make the circuit worse.

\subsection{Limitations and outlook}
\label{subsec:disc_outlook}

Our study is limited to one device, two regions of sixteen qubits, and
circuits made of repetitions of a layer of CZ gates. The structure of
the time scale rests on a single calibration for Q87 and on another
for Q89. The comparison between corrections other than the measured
ones rests on a change of reference frame, which we validated against
the measured corrections but which is not a direct measurement for
each of them. The leakage caused by the $X$ gates of the echo test is
only bounded, and the decision rule registered for that test did not
include all its uncertainties (Appendix~\ref{app:prereg}). Virtual $Z$
rotations, in addition, cannot remove the conditional phases or the
coherent errors that are not rotations about $Z$.

Several directions follow from these results. Measurements at the
level of the pulses, such as the step response of the flux lines of
the couplers~\cite{Rol2020}, would test the mechanism proposed above.
Circuits that alternate single-qubit gates and CZ gates, such as
Trotterized evolutions, combined with twirling, are the natural next
setting, since there the context of each gate includes the gaps left
by single-qubit gates. Context models could be learned for these
circuits and included in the noise models used for error mitigation,
and the corrections could be implemented as a compilation pass that
assigns to every gate the rotation of its context. Finally, the
question of how common the effect is would be answered by repeating
these measurements on other processors with tunable couplers, including
those built from CZ gates by other manufacturers~\cite{Fernandez2026}.

\section{Conclusions}
\label{sec:conclusions}

We have shown that the coherent error of a CZ gate on an IBM Heron
processor is a property of the gate together with its context, the CZ
gates that act on the same pair immediately before and after it. This
holds for the single-qubit phases and for the conditional phase of the
gate. It is visible at the level of the circuit, without access to the
pulses, and consistent with a memory of the flux pulse of one gate that the
next one inherits. Its size varies widely between gates:
moderate effects are common in both regions we studied, while one
pair, also anomalous in the errors reported by the manufacturer, shows
an effect large enough to change the sign of the error. Across
calibrations, its sign persisted while its size changed.

This calls for treating each gate together with its context, in noise
models and corrections alike. The single-qubit part can be removed by
the compiler at no cost in execution. After every calibration, three
short blocks of circuits suffice to learn the context; the
corresponding virtual rotations remove most of the error above the
shot-noise floor, and they remain valid within a Pauli twirl, which
can then convert what remains into stochastic noise. Calibrating a gate in isolation, the usual practice, misses this part
and can make circuits worse, and calibrating it in a periodic sequence
captures it, where the effect is large, only at the depth used to
calibrate it. The context-dependent conditional phase, which the
compiler cannot reach, sets the limit of this approach, and removing
it requires acting on the gates themselves, at the level of their
calibration or of their pulses. Since learning and correcting the context requires only standard gates,
any user of a cloud processor can do so today, while the conditional
part is a task for those who calibrate the device.

\begin{acknowledgments}

\end{acknowledgments}

\appendix

\section{Scheduling gaps between consecutive layers}
\label{app:gaps}

The circuits of the depth and separation datasets contain a barrier
across the sixteen qubits between consecutive layers, but none between
the preparation and the first layer, or between the last layer and the
basis rotation (those of Ref.~\cite{PerezUribe2026}, with a single
layer, contained no barriers). The
single-qubit gates of the preparation depend on the input state of
each qubit and last up to 64~ns, and those of the basis rotation up to
32~ns. When the circuit is scheduled with the durations of the device,
the barrier between layers synchronizes all qubits, so a pair whose
preparation or basis rotation is shorter than those of the other pairs
may wait at a junction between two of its CZ gates.

Where this wait appears depends on the scheduling convention, which
the backend does not document for circuits executed without dynamical
decoupling. Scheduled as soon as possible, a pair with a short
preparation starts its first gate early and waits 64~ns at the first
junction. Scheduled as late as possible, the convention used by
default in the scheduling tools of Qiskit, a pair with a short basis
rotation ends its last gate late and waits 32~ns at the last junction
instead. Since there is no single-qubit gate between intermediate
layers, intermediate junctions never have a gap in either convention.
The number of affected junctions is set by the preparation and basis
rotation of each setting, so it is the same for every $k$ and in both
datasets, which share their settings: a given pair has a gap in 3 to
9\% of the circuits as soon as possible, and in 7 to 13\% as late as
possible, at a single junction. In proportion to all the junctions of
a block, this is 5.5, 2.8 and 1.8\% for $k=2$, 3 and 4 as soon as
possible, and 11.0, 5.5 and 3.7\% as late as possible. The same
junctions of the separated sequences of the separation dataset last
$\tau+64$ or $\tau+32$~ns instead of $\tau$, in the same proportions.

Since separating two CZ gates by 32 or 64~ns removes most or all of
the context effect in Q87 (Sec.~\ref{subsec:res_timescale}), the
affected circuits behave partly as sequences of separated layers. The
angles measured for back-to-back layers are therefore averages over a
small fraction of circuits with a gap, and slightly underestimate the
effect of an exact junction. The verification dataset quantifies this
bias directly: its sequence of four layers with $\tau=0$, built with
barriers around every layer so that no junction has a gap, can be
compared with the uncorrected sequence of four layers of the depth
dataset, executed again in the same job.
For Q87, the qubit with the largest context effect, the two give
accumulated rotations within 9~mrad of each other, so the gaps do not
bias the angles measurably.

The blocks of the verification dataset avoid these gaps in two ways.
In the blocks of the second group, a barrier after the preparation,
around every layer and before the basis rotation fixes the gap between
consecutive CZ gates to exactly $\tau$ in every pair, junction and
circuit, which we verified by scheduling every circuit with the
timing constraints of the device in both conventions. For
Layer~B$_\text{even}$, whose gate between Q109 and Q110 lasts 84~ns
and the other five 68~ns, a barrier across the sixteen qubits would
make the five shorter pairs wait about 16~ns at every junction. In these blocks, the barriers act on each pair alone, so
that every pair chains its gates without any gap.
With these barriers, the gates of Q109--Q110 fall 16~ns further
behind those of the other pairs at every layer, and overlap in time
with gates of the adjacent layers of the neighboring pairs Q107--Q108
and Q111--Q112, which could contribute to the small context effects
of this layer (Sec.~\ref{subsec:res_generality}).

The blocks of the correction dataset use the same barriers as those of
the depth dataset, and the scheduling gaps, counted directly from the circuits submitted
to the device, are the same as in the depth dataset, which shares their
settings: 11.0\% of the pairs and circuits have a gap of 32~ns at the
last junction as late as possible, and 5.5\% one of 64~ns at the first
junction as soon as possible, at every $k$. Without the barriers, no
junction of any block has a gap. Inserting or
removing barriers also shifts the rotation of a layer, as the change of
a single layer of Q87 from $-214$ to $-187$~mrad shows
(Sec.~\ref{subsec:res_timescale}), so we compare only blocks with the
same barriers.

\section{Fit of the effective angles and uncertainties}
\label{app:fit}

\paragraph*{Model.} For a block with $k$ layers, the outcome
probabilities of a setting are computed by preparing the product input
state, applying the ideal layer $k$ times, then on every qubit the
unitary $U_i=\exp[-\mathrm{i}(\theta^x_i X+\theta^y_i Y+\theta^z_i
Z)/2]$ followed by a one-body Pauli channel, and finally the basis
rotation and the readout matrices of the job, obtained from all its
interleaved calibration circuits. The Pauli channel applies each Pauli
operator $P$ with probability $(1-e^{-2\lambda_P})/2$, with three rates
$\lambda_P\geq0$ per qubit. Before the unitaries, a phase $\exp(-\mathrm{i}\gamma Z_iZ_j/2)$ acts
on every pair $ij$ with a CZ gate. A positive $\theta^z_i$ corresponds to a
rotation $R_Z(\theta^z_i)$ in the convention of Qiskit, which the
correction $R_Z(-\theta^z_i)$ cancels. Since every gate of the layer
acts within a pair, the probabilities factorize over the six pairs and
four idle qubits, and the likelihood is maximized exactly, with all
the shots of every setting of the block. The angle of the correction
of a context, $\phi$, is the rotation about $Z$ that removes the $Z$
component of its unitary: writing $U=a\,I-\mathrm{i}\,\mathbf{b}\cdot
\boldsymbol{\sigma}$, it is $\phi=2\arctan(b_z/a)$, which differs from
$\theta^z$ only through the small components about $X$ and $Y$.

\paragraph*{Uncertainties.} We estimate the uncertainty of every
quantity through a nonparametric bootstrap over the settings, with
2000 replicas. Each replica draws multinomial weights $w_u$ for the
settings $u$, and the same weights are used for all the blocks and
models of a dataset, so that blocks sharing their settings are
resampled together and their differences are paired. Instead of
refitting each replica, we use the linearized estimate
\begin{equation}
    \hat{x}_b = \hat{x} - H^{-1}\sum_u (w_u-1)\,g_u,
    \label{eq:linear_bootstrap}
\end{equation}
where $\hat{x}$ are the fitted parameters, $g_u$ the gradient of the
negative log-likelihood of setting $u$, and $H$ its Hessian, inverted
by blocks, with a pseudoinverse along directions that the data do not
fix. In Ref.~\cite{PerezUribe2026}, this estimate agreed with exact
refits. The resulting uncertainties of the effective angles exceed
those given by the Fisher information by a median factor of 1.3 in
the depth and separation datasets and 1.6 in the control dataset, and
by up to 2 to 2.5 for one angle in ten. This excess reflects a
variation between settings that the model does not capture, and
significances based on the Fisher information would be overestimated
accordingly. Joint tests over several qubits use $\chi^2=D^\top
\Sigma^{-1}D$, with $\Sigma$ the bootstrap covariance, and agree with
the $p$-values obtained directly from the replicas. With the conditional phases of Sec.~\ref{subsec:learning}, we checked
this estimate against exact refits of 100 bootstrap replicas for the
context terms of Q87, Q91, Q92 and the pairs Q87--Q88 and Q91--Q92 in
the depth, separation, verification and correction datasets: the exact
uncertainties lie between 0.83 and 1.20 times the linearized ones in
all 42 cases. The exception is Q89 in the separation dataset, where its
context terms and the conditional phase of the pair Q89--Q90 form a
nearly degenerate direction along which the linearization fails,
giving uncertainties ten times too large; there we use the exact ones,
11~mrad for both $\Delta_\text{fl}$ and $\Delta_\text{mid}$ instead of
128 and 111~mrad.

\paragraph*{Initialization error.} In Ref.~\cite{PerezUribe2026}, part
of the error attributed by the readout calibration to the measurement
was found to act before the CZ gates, as a residual excited population
at initialization. We test whether it affects the angles by adding to
the model a population $p_i$ for every qubit, shared by all the blocks
of a dataset, which replaces each input state $\rho$ by
$(1-2p_i)\rho+p_i I$. The readout matrices are corrected so that the
model still reproduces the calibration circuits, which bounds $p_i$
from above. Over the 16 additional parameters, this improves the
log-likelihood by 152 and 377 in the depth and separation datasets,
and the loss on held-out settings in a fivefold cross-validation by
0.3 and $0.4\times10^{-3}$~nats per shot ($z=4.4$ and 5.1). The whole
improvement comes from the blocks with odd $k$, as expected: with an
odd number of layers, a CZ gate maps the reduced polarization of the
partner qubit onto the coherences of each qubit, whereas with an even
number the gates cancel. No effective angle changes by more than 0.2
standard deviations, or 1~mrad, those of blocks with even $k$ not at
all, and no angle of the context model by more than 0.35 standard
deviations, with changes of at most 0.5~mrad for Q87. The coherent
fractions of Sec.~\ref{subsec:res_depth} change by at most two
points, and the mean squared errors not at all at the precision we
quote. The fitted populations are small, below 0.7\%, and several of
them reach their upper bound in the depth dataset. Unlike in
Ref.~\cite{PerezUribe2026}, they do not correlate with the excess of
our calibrated readout errors over those reported by the manufacturer,
so we do not interpret them further.

\paragraph*{Errors before and after the layer.} The effective angle
places the whole rotation after the last layer. To check that this
choice does not bias it, we also fit a model with a single-qubit
unitary and one-body Pauli noise before and after every layer, shared
by the $k$ layers of a block, with an initialization error and a final
channel. Rotations about $Z$ commute with the gates, so we place all
of them in the final channel; the remaining degeneracies, between the
channel after one layer and that before the next, are fixed by sharing
the channels across layers and by a weak regularization towards the
smallest rotations. The rotation about $Z$ of this model agrees with
the effective angle within one standard deviation in 223 of 228 cases
over both datasets, and the five exceptions, below 1.2 standard
deviations, all lie in the blocks with $X$ gates between the layers.

\section{Identifiability of the context model}
\label{app:identifiability}

The context model has four channels, for the isolated, first,
intermediate and last layers, each with three angles and three Pauli rates on every qubit and a
conditional phase on every pair. They are fitted in sequence by maximum
likelihood, each with the previous ones fixed: the isolated channel to
the blocks with $k=1$, using the training settings of the main
dataset, the first and last channels together to the block with $k=2$,
and the intermediate channel to the block with $k=3$. The bootstrap of
Appendix~\ref{app:fit} propagates the uncertainty of each step to the
next, since the same weights are used for all of them.

Not all of these parameters are fixed by the data. The first and last
layers appear together in every sequence, and rotations about $Z$
commute with the CZ gates, so a rotation about $Z$ can be moved from
the first channel to the last one without changing any outcome
probability: only the sum of their $Z$ angles is determined. Fitting
both freely, the log-likelihood changes by $2\times10^{-5}$ between
very different splits, and the optimizer settles on large angles of
opposite signs, up to about $\pm3$~rad for Q89, that cancel in every
prediction. We therefore set the two $Z$ angles equal, which removes
16 parameters and leaves 368 without the conditional phases. For the same reason, we set the conditional phases of the first and
last channels equal, which leaves 18 conditional phases, one per pair
for the isolated, intermediate and combined first and last contexts. The predictions of both versions for
every block agree within 0.02 in the mean squared error relative to
the shot-noise floor. The components about $X$ and $Y$ and the Pauli
rates of the first and last channels remain distinguishable, since an
error after the first layer passes through the following CZ gates,
which map it onto the partner qubit, whereas one after the last layer
does not.

The errors of state preparation and measurement occur once per
circuit. The model has no parameter acting on the block with $k=0$,
which is used only as the reference of the effective angles, so these
errors are absorbed by the channels adjacent to preparation and
measurement: the isolated channel, which contains both, and the first
and last channels, which together contain them once. The intermediate
channel, which is never adjacent to them, describes the error of a
gate inside a sequence alone, and a sequence of $k\geq2$ layers
counts these errors exactly once, as the data do. For the same
reason, the virtual $Z$ corrections derived from the isolated, first
and last channels also cancel the small rotation of state preparation
and measurement, of $-11$~mrad for Q87, which the uncorrected angles
of Sec.~\ref{subsec:res_context} include.

The model also cannot tell a memory of the immediate neighbors from one
that reaches the second neighbors. Suppose that, besides the rotation
$s$ added by each junction, every pair of layers two positions apart
adds a rotation $c$. A sequence of $k$ layers has $k-1$ junctions and
$k-2$ such pairs, exactly as many as its intermediate layers, so the
fit absorbs $c$ into the intermediate channel,
$\Delta_\text{mid}=s+c$, while $\Delta_\text{fl}=s$, and the
predictions for every $k$ are unchanged. A memory of this range shows
only as a difference $\Delta_\text{mid}-\Delta_\text{fl}$, which can
equally come from junctions that do not add independently. A memory
of the third neighbors, with $k-3$ pairs, is not absorbed in this way,
and would appear first as an error of the prediction at $k=4$.

The model is not identifiable beyond these degeneracies with the data
used here, but it is also not overfitted: fitted to the blocks with
$k\leq3$, it predicts the accumulated angles of the block with $k=4$
within two standard deviations for eleven of the twelve qubits with a
CZ gate in both datasets, and with root mean square errors of 16 and
52~mrad at $k=4$ and 6 in the verification dataset, small compared
with accumulated angles of up to 1.6~rad
(Sec.~\ref{subsec:res_context}).

\section{Pair channels and coherent fraction}
\label{app:pairs}

\paragraph*{Fit.} Since every CZ gate of Layer~B$_\text{odd}$ acts
within a pair of qubits that takes part in no other gate, the process
of $k$ layers factorizes over the pairs. For each pair and block, we
fit a general two-qubit channel $\mathcal{E}_k$ by maximum likelihood
to the marginal counts of the pair, with the ideal CZ gates applied $k$
times before it and the readout matrices of the job after it. The
channel is given by 16 Kraus operators of dimension $4\times4$,
obtained as the blocks of the isometry $V(V^\dagger V)^{-1/2}$ of an
unconstrained complex matrix $V$ of dimension $64\times4$, so that it
is completely positive and trace preserving by construction. With 100
settings, about 77 of the 144 combinations of input states and bases
of a pair are sampled, and the data alone do not fix every direction of
a general channel. The fitted channels lie on the boundary of the
completely positive set, which fixes the remaining directions, and
fits from five random starting points give the same infidelities to
four digits.

\paragraph*{State preparation and measurement.} The fitted channel
$\mathcal{E}_k$ includes the errors of state preparation and
measurement, which do not depend on $k$. We remove them as
$\mathcal{N}_k=\mathcal{E}_0^{-1}\mathcal{E}_k$, where $\mathcal{E}_0$
is the channel fitted to the block without CZ gates, and decompose
$\mathcal{N}_k$ as in Ref.~\cite{PerezUribe2026}. Its average gate
infidelity $r$ is split through the polar decomposition $T=OS$ of its
unital block into the infidelity $r_S$ of the positive part $S$, which
we call incoherent, and the remainder $r-r_S$, which we call coherent.
The map $\mathcal{N}_k$ is not exactly a channel, and its infidelity
can be small or even negative when that of $\mathcal{E}_k$ is close to
that of $\mathcal{E}_0$. This happens for $k=1$ in the separation
dataset, where the sum of $r$ over the six pairs is
$(44\pm7)\times10^{-3}$ but falls below a quarter of its value in
1.4\% of the bootstrap replicas, so that the coherent fraction, a ratio
of two small numbers, is not determined; the sums themselves are. The
same quantities computed from $\mathcal{E}_k$, without removing state
preparation and measurement, give lower coherent fractions, 20 to
57\% between $k=1$ and 4 in the depth dataset, with the same dip at
$k=2$. The coherent part could also be defined as the infidelity of the
channel whose unital block is $O$; since infidelities do not add
exactly under composition, this gives slightly larger coherent
fractions, by at most one point for $k\leq2$ and up to 4 and 6 points
for $k=4$ and 6. We use $r-r_S$, as in Ref.~\cite{PerezUribe2026}.

\paragraph*{Bias and uncertainties.} A general channel fitted to a
finite number of shots absorbs part of the shot noise as error. We
correct this bias as $2\hat{x}-\bar{x}^\ast$, where $\hat{x}$ is the
value of the fit and $\bar{x}^\ast$ the mean over bootstrap replicas,
applied separately to the sums of $r$, $r_S$ and $r-r_S$ over the six
pairs. The replicas are those of the nonparametric bootstrap of
Appendix~\ref{app:fit}, with the same weights for all blocks, but the
channels are refitted in each of 500 replicas rather than linearized,
since the estimator lies on the boundary of the completely positive
set, where the linearization fails. We tested this procedure on
synthetic data generated from the channels fitted to the pair
Q87--Q88 with $k=2$ and 4, with the settings, number of shots and
readout of the depth dataset, over five synthetic datasets for each
$k$. Without correction, the coherent infidelity is overestimated by
about 6\% for $k=2$, where it is small, $2.5\times10^{-3}$, and by less
than 1\% for $k=4$; the correction removes the first bias, and the
coherent fraction is unbiased within half a point both with and
without it. The bootstrap uncertainties agree with the spread between
synthetic datasets for $r$, $r_S$ and the coherent fraction, and
overestimate it by a factor of 1.6 to 2 for the coherent part, whose
error bars are therefore conservative. On the real data, the
correction moves the coherent fractions by up to three points, about
one standard deviation, more than on the synthetic ones, presumably
because of the variation between settings that the synthetic data do
not contain; we quote the corrected values and regard this shift as
a systematic uncertainty of that size. We give the standard deviation
of the replicas, or its robust version based on the median absolute
deviation where outliers are present. The uncertainties of
$\mathcal{N}_k$ agree with those of a parametric bootstrap, since the
variation between settings that exceeds the model affects the blocks
with $k=0$ and $k$ alike and cancels in
$\mathcal{E}_0^{-1}\mathcal{E}_k$; those of $\mathcal{E}_k$ exceed
them by about 30\%, as for the effective angles. Across blocks, the
uncertainty of the sum of the coherent part is 1 to $3\times10^{-3}$,
and that of the incoherent part 7 to $9\times10^{-3}$.
\section{Construction and checks of the correction circuits}
\label{app:circuits}

\paragraph*{Construction.} The corrected blocks with $k\leq4$ were
built from the transpiled circuits of the depth dataset, to which only
a virtual rotation $R_Z(-\phi_i^{c})$ was added on each qubit of every
pair after every CZ gate, $12k$ rotations per circuit. The uncorrected
block with $k=6$ and its corrected version were built with the same
transpilation. A check before execution verified, circuit by circuit,
that every corrected circuit equals its uncorrected version plus
exactly these $12k$ rotations, with the same CZ gates and the same gaps
between them, and that the construction reproduces gate by gate the
400 circuits of the depth dataset with $k=1$ to 4 when transpiled with
the properties of the device on the day of execution. In the blocks
that measure the time scale, a barrier after the preparation, around
every layer and before the basis rotation fixes the gap between
consecutive CZ gates; scheduling every circuit with the timing
constraints of the device, a time step of 4~ns and an alignment of one
step, in both conventions of Appendix~\ref{app:gaps}, the gap is
exactly $\tau$ at every junction. In the blocks of
Layer~B$_\text{even}$, the barriers act on each pair, and the gap
between consecutive gates of a pair is zero at every junction. All
circuits contain only native gates, act only on the qubits of the subgraph, or of the two zones in the correction dataset, and place CZ gates only on the pairs of the layer.

\paragraph*{Execution.} The verification dataset contains 19 blocks of
100 circuits, ten of them with 1000 shots per circuit and nine with
500, and 40 readout calibration circuits, for a total of 1940 circuits
and $1.518\times10^{6}$ shots. The time billed on the processor, 404~s,
agrees within 0.3\% with the 403~s expected from the previous datasets,
whose billed time is proportional to the number of shots. The predictions of the context model for every block were computed before submission (Appendix~\ref{app:prereg}). The correction dataset was executed on 30 November 2026 as two jobs.
Both jobs act on the 32 qubits of the two zones at once. The first,
of four blocks of 100 circuits with 1000 shots, was billed 126~s; the
second, of 15 blocks, 1500 circuits and $1.05\times10^{6}$ shots, was
billed 298~s, and was submitted three minutes after the first had
finished. The device properties reported at the execution of the two
jobs, durations, errors and coherence times, are identical.
The corrected circuits of the second job were built from the
uncorrected ones of the same job with the procedure above, and checked
in the same way. The registration of the predictions of both datasets
is described in Appendix~\ref{app:prereg}.

\paragraph*{Consistency of the correction.} Since virtual rotations
commute with the CZ gates, the effective angle of a corrected block
must satisfy
\begin{equation}
    \theta^z_i(k)\big|_\text{corr} = \theta^z_i(k)\big|_\text{raw}
    - \sum_{j=1}^{k}\phi_i^{c_j},
    \label{eq:consistency}
\end{equation}
where $c_j$ is the context of layer $j$ and both angles are measured in
the same job with the same settings. We test this relation with the
paired bootstrap of Appendix~\ref{app:fit}. Over the twelve corrected
qubits, it gives $\chi^2=11.5$, 13.8 and 13.6 for 12 degrees of freedom
for the context-aware correction at $k=4$ and 6 and for the correction
with the rotation of an isolated layer at $k=4$, with root mean square
differences of 8, 11 and 8~mrad. The four idle qubits, which are not
corrected, should not change: they give $\chi^2$ of 4.5, 1.6 and 11.4
for 4 degrees of freedom. The last value comes from Q86 in the block
with isolated rotations, at 3.4 standard deviations, which is not
reproduced in the other two blocks and is compatible with chance among
48 tests.

\paragraph*{Phases and change of reference frame.} From the orthogonal
part $O$ of the polar decomposition of $\mathcal{N}_k$, we extract the
rotation about $Z$ of each qubit and the conditional phase of the pair,
which we use for the time scale (Sec.~\ref{subsec:res_timescale}) and
the increments per layer (Sec.~\ref{subsec:res_context}) without any
composed model. To evaluate a correction without executing it, we
compose the channel $\mathcal{E}_k$ fitted to an uncorrected block with
the rotation of the reference frame of each qubit implied by the
corrections, $\sum_j\phi_i^{c_j}$, and compute from it the expectation
values of every setting. In the correction dataset, this estimate
agrees with the corrected blocks measured in the same job within one
standard deviation in both zones, for one-body and two-body expectation
values at $k=4$ and 6 (Sec.~\ref{subsec:res_samecal}).

\section{Readout calibration and its drift}
\label{app:readout}

Each dataset contains four readout calibrations: at the beginning of
the job, at one and two thirds, and at the end. The analysis uses
their average. Comparing the first and last calibrations through the
error rates $p(0|1)$ and $p(1|0)$ of each qubit, 32 comparisons per
dataset, only one exceeds three standard deviations: $p(0|1)$ of Q98
in the depth dataset, which decreased steadily during the job, from
43 to 33, 25 and 22\textperthousand\ in the four calibrations. In the
verification dataset, $p(0|1)$ of Q92 rose from 9 to about
60\textperthousand\ in the two intermediate calibrations, 13 standard
deviations away from the first and last ones, and returned to
10\textperthousand\ at the end, a transient degradation during the
job. No other intermediate calibration departs by more than five
standard deviations from the first and last ones.

These changes do not affect our results. Using the first or the last
calibration instead of the average changes the effective angles of
the twelve qubits with a CZ gate by at most 1~mrad in the depth and
separation datasets, and by at most 7~mrad in the verification
dataset, in blocks with odd $k$, presumably through Q92; their
difference from the block with $k=0$ changes by at most 5~mrad, and
the mean squared errors by at most 2\%. These changes are well below
the statistical uncertainties of the angles, 7 to 25~mrad.

Between datasets, the readout errors change more. From the depth to
the verification dataset, $p(0|1)$ and $p(1|0)$ of Q89 rose from 8.9
and 3.4\textperthousand\ to 20.3 and 10.1\textperthousand, in line with
the readout error reported by the manufacturer, while those of Q87 and
Q98 decreased. Since every dataset is analyzed with its own readout
calibration, these changes do not enter the comparison of angles
between datasets. The block without CZ gates of the verification
dataset is predicted by the ideal circuit with readout errors with a
mean squared error of 1.44 times the floor; a channel with a
single-qubit unitary and Pauli noise on every qubit brings it to 1.11
over the sixteen qubits, so most of this excess comes from small
coherent errors of state preparation and measurement, such as a
rotation of $-37$~mrad of Q112, rather than from the readout. These
errors occur once per circuit and are removed by the reference with
$k=0$ (Sec.~\ref{subsec:learning}).

\section{Estimators of the echo test}
\label{app:echo}

\paragraph*{Why CZ gates alone cannot localize the phase.} Let every
junction between two consecutive layers add a rotation $a$ to the
layer before it and $b$ to the layer after it. In any sequence of
layers and gaps with $J$ junctions, the number of layers followed by
another one and the number of layers preceded by another one are both
equal to $J$, so the accumulated rotation is
$k\phi_\text{iso}+J(a+b)$ and depends only on the sum. Since rotations
about $Z$ commute with the CZ gates, the order of the layers within a
sequence does not change this either.

\paragraph*{Blocks and estimators.} All blocks share the preparation,
a barrier on the sixteen qubits of each zone, the operations listed
below separated by such barriers, and the basis rotation. Writing $L$
for a layer of the six CZ gates and $X$ for an $X$ gate on the twelve
qubits with a CZ gate, the blocks are: R0, with no operation; R1, $L$;
S2, $L$, an idle gap of 32~ns and $L$; D2, $L$, $X$ and $L$; C1, $X$;
C2, $L$ and $X$; C2$'$, $X$ and $L$; and C3, $L$, a gap of 240~ns, $X$,
a gap of 240~ns and $L$. The $X$ gate lasts 32~ns, so S2 and D2 have
the same gap between the CZ gates, and C3 a gap of 512~ns; scheduling
every circuit with the timing constraints of the device confirms that
the $X$ gate of D2 fills the gap exactly. With $\theta$ the effective
angle of each block,
\begin{align}
    \hat s &= \theta(\mathrm{S2})+\theta(\mathrm{R0})-2\,\theta(\mathrm{R1}), \\
    \hat D &= \theta(\mathrm{D2})+\theta(\mathrm{C1})-\theta(\mathrm{C2})-\theta(\mathrm{C2'}),
\end{align}
and $a=(\hat s-\hat D)/2$, $b=(\hat s+\hat D)/2$. The combination
$\hat s$ is that of $\Delta_\text{fl}$ in the context model, for two
layers 32~ns apart instead of consecutive. In $\hat D$, the blocks C1,
C2 and C2$'$ cancel the rotation of the $X$ gates and those of state
preparation and measurement; the simple difference
$D_\text{raw}=\theta(\mathrm{D2})-\theta(\mathrm{C1})$ gives
$+287\pm15$~mrad, close to $\hat D=+314\pm18$~mrad. In C3, the context
effect has decayed by the time of the $X$ gate
(Sec.~\ref{subsec:res_timescale}), and the corresponding null control
gives $+3\pm14$~mrad. All blocks use the 100 test settings, executed
with 500 shots per circuit.

\paragraph*{Conditional phase and leakage.} The $X$ gates act on both
qubits of every pair, and $X\otimes X$ commutes with $Z\otimes Z$, so
the conditional phase is unchanged by them; the measured difference
between the blocks with and without them is $0\pm10$~mrad for
Q87--Q88. The $X$ gates add an error of their own: the error that the
fitted model leaves unexplained grows by $0.36\pm0.09$ times the
shot-noise floor in the one-body expectation values of zone~1 when they
are inserted. This bounds any effect of these gates beyond an ideal
$\pi$ rotation, leakage included, which we cannot separate from their
own error or from the noise of a longer circuit.

\section{Registration of predictions}
\label{app:prereg}

For the verification dataset, the predictions of the context model for
every block were computed and written to a file whose header records
the time of the computation, 19:40:50~UTC on 25 November 2026, together
with the SHA-256 hashes of the circuits, input data and scripts used
to generate them. The job was created at 19:48:36~UTC, according to
the provider, and executed about an hour later. The time of the
predictions is recorded by our own script, and no hash of them was
sent outside, so this record rests on the file itself.

For the correction dataset, we registered, before the second job: the
predictions of the context model learned on the first job for every
block of the second, with and without the conditional phases; the
estimators and decision rule of the echo test; and the code that
computes them. All files were hashed with SHA-256 at 09:39:26~UTC,
six seconds before the job was submitted, and the hash was sent by
e-mail to the authors' own account while the job was running, before
it finished at 10:09:40~UTC. The uncertainties of some predictions,
which require a bootstrap of the context model, were computed after
the submission and before the results were downloaded, and sealed in
the same way. The registered download script contained an error
unrelated to the analysis; the results were retrieved with the
registered analysis modules, unmodified.

The registered rule of the echo test works with
$d=\sigma\hat D$ and $s=\sigma\hat s$, where $\sigma$ is the sign of
$\Delta_\text{mid}$ registered for each qubit ($+1$ for Q87). It
requires $s>5\sigma_s$ and a null control within two standard
deviations of zero, and classifies the result as a violation of the
assumption if $d>s+2\sigma_D$, retarded if $3\sigma_D<d\leq
s+2\sigma_D$, anticipated if $d<-3\sigma_D$, symmetric if
$|d|+2\sigma_D<s/4$, and inconclusive otherwise. The estimators
$\hat D$ and $D_\text{raw}$ must fall in the same category, otherwise
the result is inconclusive, and the fits with and without conditional
phases must agree, the first being the main one, otherwise the result
is model-dependent. For Q87, both requirements are met in both fits. With the conditional
phases, $\hat D=+314\pm18$~mrad exceeds $\hat s+2\sigma_D=+309$~mrad by
5~mrad, 0.3 standard deviations, and falls in the category of
violation, whereas $D_\text{raw}$, and both estimators without the
conditional phases, fall in the retarded one; the registered verdict is
therefore model-dependent. The verdict turns on the threshold rather
than on the signal: with the conditional phases, the uncertainty of
$\hat D$ is smaller, which lowers the threshold by 7~mrad, while
$\hat D$ rises by 6~mrad. The rule compared $\hat D$ with $\hat s$
using only the uncertainty of $\hat D$, although the two share blocks
and are correlated. A paired comparison, defined after the data were
available, gives $\hat D-\hat s=+42\pm28$ and $+33\pm35$~mrad with and
without the conditional phases, compatible with zero, that is, with
$\kappa=1$; the data do not distinguish a phase acquired entirely in
the second layer from a marginally negative contribution of the first,
$a=-21\pm14$~mrad.

\bibliographystyle{apsrev4-2}
\bibliography{referencias.bib}
\end{document}